\documentclass[aps,prb,twocolumn,superscriptaddress,amsmath,amssymb,floatfix,longbibliography]{revtex4-2}
\usepackage{graphicx,bm,xcolor,tikz,mathtools,bbm,booktabs}
\usepackage[colorlinks=true,linkcolor=blue!50!black,citecolor=blue!50!black,urlcolor=blue!50!black]{hyperref}
\usepackage{bbold}
\newcommand{\tr}{\operatorname{tr}}
\newcommand{\Tr}{\operatorname{Tr}}

\newcommand{\E}{\mathsf E}
\newcommand{\up}{{\uparrow}}
\newcommand{\dn}{{\downarrow}}
\newcommand{\Q}{\mathcal Q}

\newcommand{\Th}{\widehat T}

\newcommand{\head}[1]{\par\medskip\noindent\textit{#1.---}}
\graphicspath{{figures/}}

\begin{document}\setcounter{secnumdepth}{2}
\title{Conserved boundary  charges for integrable boundary defects}

\author{Abay Zhakenov}\email{abay.zhakenov@rutgers.edu}
\affiliation{Department of Physics and Astronomy, Center for Materials Theory, Rutgers University, Piscataway, New Jersey 08854, USA}
\author{Pradip Kattel}
\affiliation{Department of Quantum Matter Physics, University of Geneva, Quai Ernest-Ansermet 24, 1211 Geneva, Switzerland}
\author{Yicheng Tang}
\affiliation{Department of Physics and Astronomy, Center for Materials Theory, Rutgers University, Piscataway, New Jersey 08854, USA}
\author{Natan Andrei}
\affiliation{Department of Physics and Astronomy, Center for Materials Theory, Rutgers University, Piscataway, New Jersey 08854, USA}
\begin{abstract}
An integrable defect at the boundary of an open spin-$\frac12$ XXZ chain can bind a single mode to the edge, thereby partitioning the many-body spectrum into disjoint sectors depending on whether that mode is occupied or empty. While the projector onto either sector commutes with the Hamiltonian by construction, writing it as a sum over eigenstates does not make its locality apparent. Here, we construct this projector explicitly by nesting two Sklyanin double-row transfer matrices evaluated at spectral parameters separated by $i$, obtaining a matrix-product operator of bond dimension $16$ whose Pauli-string weight decays exponentially into the bulk. We carry out this construction for two integrable defects, namely a spin-$\frac12$ impurity coupled to the end of the chain and a longitudinal magnetic field on the first site. In both cases, the resulting conserved edge charge gives rise to a persistent infinite-temperature autocorrelation of boundary observables, for which we derive closed-form Mazur bounds. Moreover, a local unitary pulse flips the stored occupation with a probability that decays exponentially with its distance from the boundary, with a localization length that diverges at the unbinding threshold. In the isotropic Heisenberg chain with a boundary impurity, the operator matches Prosen's quasi-local edge mode found in the continuous-time limit of an integrable circuit, whereas in the gapped XXZ regime at zero field it reduces to Fendley's strong zero mode that pairs opposite-parity eigenstates. Away from that limit, conserved edge charges of this form persist with and without a bulk gap, and without any spectral pairing. In a boundary field, further edge charges of the same type, constructed with auxiliary spins larger than $\frac12$, detect bound states of several flipped spins. They account for the memory of the edge spin at intermediate fields, where the charge with auxiliary spins $\frac12$ is no longer localized.
\end{abstract}
\maketitle
\section{Introduction}
Integrable spin chains possess families of extensive conserved charges that strongly constrain their spectra and dynamics. These charges may be strictly local or quasi-local, and both types are generated from transfer matrices 
within the algebraic Bethe Ansatz \cite{Grabowski1995,Zotos1997,Rigol2007,EsslerFagotti2016,Ilievski2016,ProsenIlievski2013}.  Because both types are extensive and spread over the entire chain, their projection onto a fixed local operator vanishes in the thermodynamic limit. In contrast,  a conserved charge localized at a boundary would have an $O(1)$ overlap with an edge spin, thereby preserving a finite fraction of the initial edge signal at arbitrarily long times and at any temperature.

In the gapped XXZ chain, Fendley constructed such an operator explicitly in the form of an exact strong zero mode \cite{Fendley2016}, which is localized at the edge and commutes with the Hamiltonian up to corrections that are exponentially small in system size. Analogous strong zero modes have since been identified in integrable quantum circuits \cite{Vernier2024}, higher-spin chains \cite{EsslerFendleyVernier}, and chains with more general boundary conditions \cite{GehrmannEssler2025}, and appear to occur broadly across integrable chains at large anisotropy \cite{Gehrmann2026}. These operators lead to long edge coherence times \cite{Kemp2017} relevant to protected boundary memories \cite{Else2017}. However, they are tied to the gapped regime and delocalize into the bulk upon approaching the isotropic point.

We consider here the construction of such local charges in integrable models with  boundary defects \cite{Cherednik1984,Sklyanin1988}, such as a spin-$\frac12$ impurity coupled to one end \cite{AndreiJohannesson1984,FrahmZvyagin1997,Wang1997,ChenWangPu1998,Kattel2024,KattelXXZ2025} or a longitudinal magnetic field acting on the edge spin \cite{Alcaraz1987,Skorik1995,Kapustin1996,Pasnoori2023,Pasnoori2025,Pasnoori2026}. When the impurity is weakly coupled, it is screened collectively by bulk spinons, producing a Kondo cloud that can extend over large distances \cite{EggertAffleck1992,Laflorencie2008,Kattel2024}. Above a critical coupling strength, however, both defects bind a localized mode to the edge, which appears in the Bethe Ansatz as an isolated root detached from the bulk Bethe strings. In the strong-defect limit, this picture is immediate. A tightly bound impurity forms a singlet with its neighbor while a strong field pins the edge spin, leaving the rest of the chain free to occupy any state. The many-body spectrum splits accordingly into two disjoint sectors, which we refer to as towers of eigenstates. One tower consists of all states in which the boundary mode is occupied, while the second tower consists of all states in which it is empty, with each tower containing all bulk excitations built on top of the corresponding edge state. This decomposition of the Hilbert space already produces clear thermodynamic signatures, such as a nonmonotonic impurity entropy \cite{Zhakenov2025}.

Recently, Prosen identified a conserved quasi-local edge mode with an exponentially decaying tail in the isotropic Heisenberg chain with a boundary impurity \cite{Prosen2026}, even though the bulk is gapless and supports no strong zero mode. Notice that this operator emerges precisely at the value of  the impurity coupling where the boundary bound mode forms \cite{Kattel2024,Zhakenov2025}. In this work, we establish the direct link between the bound mode and this conserved charge, and show that the same mechanism operates for other integrable boundary defects. In particular, we construct the conserved operator that measures the occupation of the bound mode, corresponding to a single classical bit encoded at the edge. Membership in either tower is automatically conserved under time evolution. However, proving that this bit  can be inferred from spins near the boundary with exponentially small error is the nontrivial step. We accomplish this by writing the projector onto the occupied tower in terms of two nested double-row transfer matrices. An outer transfer matrix evaluated at a degenerate value of the spectral parameter amplifies the states of the desired tower. The amplification depends on the bulk roots, however, and close to the threshold the eigenvalues of the two towers even overlap. An inner transfer matrix with a shifted spectral parameter cancels this dependence, so that all the states of the tower get the same weight. Carrying out this construction for the open XXZ chain with either a boundary impurity or a boundary magnetic field yields a uniform algebraic structure and identical bulk decay profiles for the two defects. 
In a boundary field, additional conserved edge charges arise when the auxiliary spin $1/2$ is replaced by a larger spin $n/2$, obtained by fusing $n$ spins. Each of them is tied to a bound state of $n$ flipped spins at the edge. When the boundary field is lowered below $\Delta+1$, a single flipped spin is no longer bound in the all-up state and the first charge delocalizes, but the charges with larger $n$ can remain localized. Together, all the localized charges account for the edge-spin memory that remains at these fields.

\begin{figure*}[t]
\centering
\includegraphics[width=0.24\linewidth]{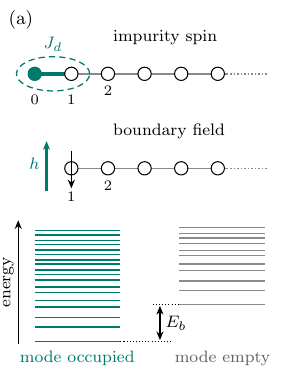}\includegraphics[width=0.76\textwidth]{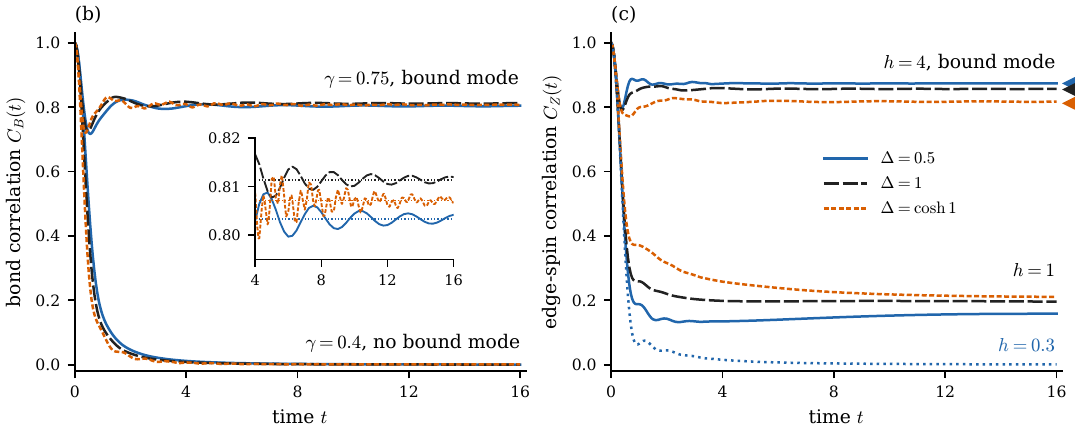}
\caption{Infinite-temperature edge memory. (a) Sketch of the two integrable defects, where a strongly coupled impurity forms a singlet with its neighbor and a strong magnetic field pins the edge spin. In either case, the bound mode separates the spectrum into occupied and empty towers, with an energy cost $E_b$ to empty the mode. (b) Autocorrelation of the impurity-chain bond for the impurity defect with $N=100$ spins. It decays to zero below the bound-mode threshold ($\gamma=0.4$; for $\Delta>1$ to a small non-zero value not visible here) and approaches a finite plateau above it ($\gamma=0.75$). In the inset, the late-time plateau is compared with the analytical bound from the edge charge (dotted lines). (c) Edge-spin autocorrelation for the boundary field with $N=100$ spins at the same anisotropies as in (b). At $h=4$, the mode is bound on the all-up and on the all-down background, and the signal saturates at the charge contribution (triangles on the right). At $h=1$, it is bound only on the all-down background, and the smaller residual plateau comes from the charges with larger auxiliary spins (Sec.~\ref{sec:memory}). For $\Delta=0.5$ and $h=0.3$ (dotted line), no mode is bound and the autocorrelation decays to zero. The curves are computed with ITensor~\cite{itensor,itensorpaper} by evolving the observable as an MPO (TEBD) with maximum bond dimension $\chi=256$ and truncation cutoff $10^{-10}$. We use a fourth-order Trotter decomposition (ten sweeps per time step) with step $\delta t=0.125$ in (b) and $0.2$ in (c), and $\delta t=0.05$ at short times. For $\Delta=\cosh1$ and $\gamma=0.75$ we use $\delta t=0.0625$ and $\chi=192$. The operator $O$ is evolved up to $t=8$, and $C(2t)=(O(-t)|O(t))$ gives the curves up to $t=16$.
Further details are given in Appendix~\ref{app:num}.}
\label{fig:memory}
\end{figure*}

Physically, the localized charge enforces an infinite-temperature edge memory, as shown in Fig.~\ref{fig:memory}. A finite component of the edge operator autocorrelation fails to decay, with a magnitude governed by its Hilbert-Schmidt overlap with the charge, while a local pulse applied away from the boundary disturbs the stored bit with a probability that falls off exponentially in distance. Our formula also unifies the previously known limits. For the isotropic impurity chain, it reproduces Prosen's operator in the continuous-time limit of the integrable circuit, and in the gapped XXZ regime it tracks the bound mode down to zero field, where it coincides with Fendley's strong zero mode. Generically, however, the two towers lie at different energies and can even have unequal Hilbert-space dimensions, which shows that persistent edge memory stems from the bound mode itself regardless of a bulk gap or level pairing.

The remainder of the paper is organized as follows. In Sec.~\ref{sec:defects}, we define the models and review the boundary bound modes and the tower decomposition. In Sec.~\ref{sec:construction}, we derive the nested transfer-matrix representation of the projector and extend it to larger auxiliary spins, and in Sec.~\ref{sec:length} we analyze its matrix-product structure and localization length. In Sec.~\ref{sec:memory}, we compute the infinite-temperature edge memory and the leakage induced by local pulses. Section~\ref{sec:szm} discusses the zero-field limit and its relation to the strong zero mode. Open questions and extensions are discussed in Sec.~\ref{sec:discussion}, followed by brief conclusions in Sec.~\ref{sec:conclusions}. Technical derivations and numerical procedures are presented in the Appendices.

\section{Two types of defects and their bound modes}\label{sec:defects}

\subsection{The model}

We consider an open spin-$\frac12$ XXZ chain with a defect at its left boundary, described by the Hamiltonian
\begin{equation}
H=\sum_{j=1}^{L-1}\left(\sigma^x_j\sigma^x_{j+1}+\sigma^y_j\sigma^y_{j+1}+\Delta\,\sigma^z_j\sigma^z_{j+1}\right)+H_{\rm def},
\label{eq:H}
\end{equation}
where $\sigma^\alpha_j$ are Pauli matrices, $\Delta\geq0$, and the bulk exchange coupling is set to unity. We refer to $\Delta\leq1$ and $\Delta>1$ as the gapless and gapped XXZ regimes, respectively. For the boundary term $H_{\rm def}$, we study two choices. The first is an extra spin-$\frac12$ impurity located at site $0$,
\begin{equation}
H_{\rm def}=J_d\left(\sigma^x_0\sigma^x_1+\sigma^y_0\sigma^y_1+\Delta_d\,\sigma^z_0\sigma^z_1\right),
\label{eq:Himp}
\end{equation}
and the second is a longitudinal magnetic field acting on the first spin,
\begin{equation}
H_{\rm def}=h\,\sigma^z_1 .
\label{eq:Hfield}
\end{equation}
The right boundary is open and free. Writing $N$ for the total number of spins, we have $N=L+1$ for the impurity problem and $N=L$ for the boundary field.

Both boundary couplings are integrable. Setting $\Delta=\cos\theta$, where $\theta$ is real for $\Delta\leq1$ and imaginary for $\Delta>1$, we parametrize the defect strength in either case by a single variable $\gamma$ as
\begin{equation}
\begin{gathered}
J_d=\frac{\cos\theta\gamma}{1-\sin^2\theta\gamma/\sin^2\theta},\qquad
\Delta_d=\frac{\Delta}{\cos\theta\gamma},\\
h=\sin\theta\,\cot[\theta(1-\gamma)] .
\end{gathered}
\label{eq:map}
\end{equation}
At the isotropic point $\Delta=1$, Eq.~\eqref{eq:map} reduces to $J_d=1/(1-\gamma^2)$, $\Delta_d=1$, and $h=1/(1-\gamma)$. Setting $\gamma=0$ in the impurity case recovers a homogeneous bulk bond, while both $J_d$ and $h$ diverge as $\gamma\to1$. Weaker defects correspond to imaginary $\gamma$ ($J_d<1$) or negative $\gamma$ ($h<\Delta$). Since an impurity with $J_d<1$ always remains in the Kondo-screened phase with a single tower \cite{Kattel2024,KattelXXZ2025}, it will not concern us below. Throughout this paper, we consider only antiferromagnetic impurity couplings, $J_d>0$. For the boundary field, we restrict to $h\geq0$ by spin-flip symmetry.

\subsection{From strong to weak defects}

In the strong-defect limit, the spectral splitting is obvious. Let us first consider the impurity in the limit $J_d\to\infty$, where spins $0$ and $1$ lock into either a singlet or a triplet separated by a gap $4J_d$, while the remaining $N-2$ spins are unconstrained. The Hilbert space decomposes accordingly into a singlet tower of dimension $2^{N-2}$ and a triplet tower of dimension $3\times 2^{N-2}$, corresponding to a ratio of $1$ to $3$. Likewise, a strong magnetic field $h\to\infty$ aligns  spin $1$ opposite to the field, with an energy penalty $2h$ to flip it, dividing the eigenstates into two equal towers of dimension $2^{N-1}$. In both cases, the conserved information bit is simply the local state of the defect, i.e., singlet versus triplet for spins $(0,1)$, or down versus up for site $1$. This bit is measured by the strictly local projectors
\begin{equation}
\tfrac14\left(1-\bm\sigma_0\cdot\bm\sigma_1\right)\qquad\text{and}\qquad \tfrac12\left(1-\sigma^z_1\right)
\label{eq:strong}
\end{equation}
acting on two spins and one spin, respectively.

At finite coupling, bulk exchange with site $2$ breaks the conservation of the bare operators in Eq.~\eqref{eq:strong}. However, the exact Bethe Ansatz solution shows that the two-tower partitioning of the spectrum survives \cite{Kattel2024,KattelXXZ2025,Skorik1995,Kapustin1996,Pasnoori2023,Pasnoori2025,Pasnoori2026}. Alongside the ordinary bulk roots, the Bethe equations admit an isolated boundary root of the form
\begin{equation}
\mu_b=i\left(\gamma-\tfrac12\right),
\label{eq:root}
\end{equation}
which corresponds to a spin flip bound to the edge whenever
\begin{equation}
\begin{aligned}
&J_d>J_c=\frac{\sqrt2\,(1+\Delta)^{3/2}}{1+2\Delta}&&\text{(impurity)},\\
&h>h_{c,2}=\Delta+1\ \text{or}\ h<h_{c,1}=\Delta-1&&\text{(field)}.
\end{aligned}
\label{eq:threshold}
\end{equation}
Both $J_d>J_c$ and $h>h_{c,2}$ translate to $\gamma>\frac12$, which gives $J_c=4/3$ and $h_{c,2}=2$ in the isotropic chain. Every eigenstate either includes $\mu_b$ (mode occupied) or excludes it (mode empty) \footnote{We count the roots from the state with all spins up. For the field, the mode is often defined with respect to the opposite reference state. It is then empty in the ground state, and the names of the two towers are interchanged.}. Thus, the spectrum remains partitioned into two towers with the exact same dimensions as in the strong-defect limit, as summarized in Table~\ref{tab:defects}. The weak-field window $0\leq h<h_{c,1}$ occurs only in the gapped regime $\Delta=\cosh\eta>1$ ($\eta>0$), where the parametrization becomes $h=\sinh\eta\tanh[\eta(1-\gamma)]$, the binding condition is again $\gamma>\frac12$, and the root in Eq.~\eqref{eq:root} shifts by $\pi/(2\eta)$ along the real axis. We defer a detailed analysis of this regime to Sec.~\ref{sec:szm}.

Notice that the thresholds in Eq.~\eqref{eq:threshold} already follow from a single magnon on the fully polarized up-spin state. For the boundary field, flipping site $1$ removes one Ising neighbor, raising the energy by $2\Delta$, while aligning against the field lowers it by $2h$. Solving the one-particle Schr\"odinger equation yields $\psi_j\propto(\Delta-h)^{-j}$, which is normalizable precisely when $|h-\Delta|>1$, i.e., $h>h_{c,2}$ or $h<h_{c,1}$. On the fully polarized down-spin state, the field binds a flipped spin in a
wider range, for $h+\Delta>1$ (Sec.~\ref{sec:memory}). When we say that the mode is
bound without naming the background, we mean that Eq.~\eqref{eq:threshold} holds. For the impurity defect, the single-magnon wavefunction carries the same geometric decay factor as $\psi_j$ between consecutive bulk sites, written in terms of $\gamma$ as $-\sin[\theta(1-\gamma)]/\sin(\theta\gamma)$, whose modulus drops below unity for $\gamma>\frac12$ (Appendix~\ref{app:flat}). 

\begin{table}[b]
\caption{Summary of the two boundary defects. Here $P$ projects onto the tower with the mode occupied, which contains the ground state.}
\label{tab:defects}
\begin{ruledtabular}
\begin{tabular}{lcc}
 & Impurity & Field\\
\hline
Strong defect & singlet $(0,1)$ & edge spin down\\
States with occupied mode & $2^{N-2}$ & $2^{N-1}$\\
Charge $Q$ & $4P-1$ & $2P-1$\\
Eigenvalues of $Q$ & $3,\,-1$ & $1,\,-1$\\
Edge operator & $B=\bm\sigma_0\!\cdot\bm\sigma_1/\sqrt3$ & $Z=\sigma^z_1$\\
\end{tabular}
\end{ruledtabular}
\end{table}

\subsection{Localization of the occupation}

Denoting by $P$ the orthogonal projector onto the occupied tower, we define the corresponding traceless conserved charge as
\begin{equation}
Q=4P-1\ \ \text{(impurity)},\qquad Q=2P-1\ \ \text{(field)}.
\label{eq:charges}
\end{equation}
Clearly $[H,P]=0$ because $P$ projects onto a collection of energy eigenstates. Of course, the projector onto an arbitrary subset of eigenstates also commutes with $H$ and is ordinarily completely nonlocal. Establishing that $P$ retains finite support near the boundary, smoothly generalizing Eq.~\eqref{eq:strong}, is our central task.

The free-fermion point $\Delta=0$ illustrates what to expect. Under a Jordan--Wigner mapping taking flipped spins to spinless fermions, the boundary-field chain becomes a tight-binding chain with an on-site potential $-2h$ at $j=1$. For $h>1$, a single bound orbital splits off below the band,
\begin{equation}
\psi_b(j)\propto(-1/h)^j,
\label{eq:orbital}
\end{equation}
and the projector is simply its occupation number $P=n_b$. Its weight beyond site $j$ falls off as $h^{-2j}$ because the orbital is spatially localized, with no bulk gap or level degeneracy involved. Away from $\Delta=0$, interactions preclude a single-particle orbital description, so we turn directly to the integrable structure to construct the many-body analogue of $n_b$.

\section{Construction of the charge}\label{sec:construction}

\subsection{Spectral selection at a special point}

Following Sklyanin's boundary algebraic Bethe Ansatz \cite{Sklyanin1988}, the conserved quantities of an open chain follow from the double-row transfer matrix obtained by sending an auxiliary spin-$\frac12$ space $a$ along the chain, reflecting it off the defect, and returning it, given by
\begin{equation}
\begin{aligned}
\tau(v)&=\tr_a\!\left[T_a(v)K_a(v)\Th_a(v)\right],\\
T_a(v)&=R_{aL}(v)\cdots R_{a1}(v),\\
\Th_a(v)&=R_{a1}(v)\cdots R_{aL}(v).
\end{aligned}
\label{eq:tau}
\end{equation}
Here $R_{aj}(v)$ is the XXZ $R$ matrix coupling auxiliary spin $a$ to physical site $j$, and $K_a(v)$ is the boundary reflection matrix encoding the defect (Appendix~\ref{app:R}). Transfer matrices commute for all spectral parameters, $[\tau(v),\tau(v')]=0$, and expanding $\ln\tau(v)$ around $v=0$ yields $H$ and the usual extensive local charges. Here, we instead evaluate $\tau(v)$ at the special complex parameter
\begin{equation}
u=-i(1-\gamma),
\label{eq:u}
\end{equation}
where boundary scattering dominates the operator.

For any eigenstate $k$ specified by Bethe roots $\{\mu_j\}$, the eigenvalue $\Lambda_k(v)$ of $\tau(v)$ obeys Baxter's $T$--$\Q$ relation. At $v=u$, one of the two terms in the $T$--$\Q$ relation vanishes, such that the eigenvalue reduces to a single ratio of Baxter functions of the form
\begin{equation}
\begin{gathered}
\Lambda_k(u)\propto\frac{\Q_k(u+i)}{\Q_k(u)},\\
\Q_k(v)=\prod_j\phi\!\left(v-\mu_j+\tfrac i2\right)\phi\!\left(v+\mu_j+\tfrac i2\right),
\end{gathered}
\label{eq:TQ}
\end{equation}
where $\phi(v)=\sinh(\theta v)/\theta$. Whenever the boundary root Eq.~\eqref{eq:root} is present, a factor in the denominator $\Q_k(u)$ vanishes in the thermodynamic limit. In a finite chain, $\mu_b$ approaches $i(\gamma-\frac12)$ up to an exponentially small deviation, turning that zero into an exponential amplification of $\Lambda_k(u)$ for every eigenstate in the occupied tower, and only for those eigenstates. For $\Delta>1$, a boundary root that does not depend on the impurity parameter~\cite{KattelXXZ2025} plays a related role in the transfer-matrix construction of the strong zero mode (Sec.~5 of Ref.~\cite{EsslerFendleyVernier}).

\begin{figure*}[t]
\centering
\includegraphics{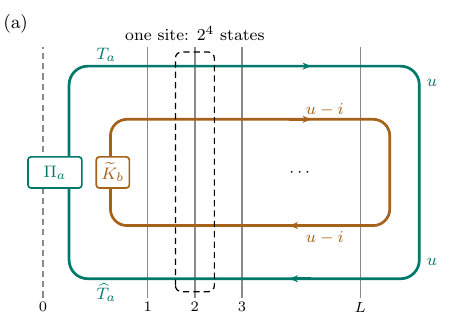}\hfill\includegraphics{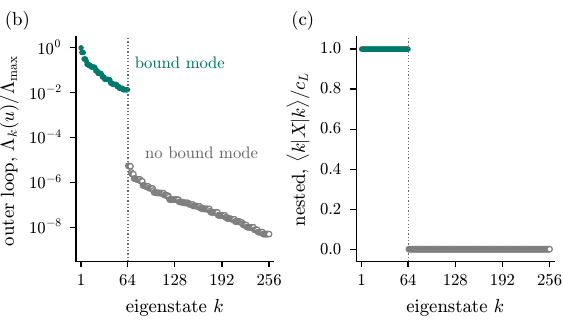}
\caption{Nested transfer-matrix construction of $P$. (a) Tensor-network representation of $X$, Eq.~\eqref{eq:nested}, with vertical lines denoting physical spins and operators acting from bottom to top. The outer loop amplifies the occupied tower and the inner loop, shifted by $i$, equalizes its eigenvalues. Defect dependence enters only through $\Pi_a$ and $\widetilde K_b$ on the left boundary, while the dashed line represents the impurity spin (absent for the field). Since both auxiliary spins traverse each site twice, the virtual bond carries $2^4=16$ states (dashed box). (b) Ordered eigenvalues of the outer transfer matrix $\tau(u)$ alone for an isotropic $N=8$ impurity chain at $J_d=2$. The $64$ states of the occupied tower are strongly enhanced but unevenly weighted. (c) Expectation values of $X/c_L$ in the same eigenbasis. After nesting, occupied- and empty-tower states converge to $1$ and $0$, respectively, within $O(10^{-4})$.}
\label{fig:network}
\end{figure*}

However, $\tau(u)$ by itself falls short of being a projector because the bulk roots still enter Eq.~\eqref{eq:TQ} and modulate the eigenvalues across the occupied tower. Figure~\ref{fig:network}(b) illustrates this spread for an $N=8$ impurity chain. Although all $64$ occupied-tower eigenvalues stand well above the remaining states, they span nearly two orders of magnitude. As $L$ grows, this dispersion widens, and near the threshold the two towers begin to overlap.

\subsection{Equalizing eigenvalues via nesting}

The residual dependence on the bulk roots can be eliminated by inserting a second transfer matrix inside the trace of the first. Looking at Eq.~\eqref{eq:TQ}, shifting the spectral parameter down by $i$ moves $\Q_k(u)$ from the denominator into the numerator. Multiplying the two eigenvalues then cancels every bulk root identically, leaving a factor governed purely by the Bethe equation of $\mu_b$, which is identical across the occupied tower. We define the nested operator
\begin{equation}
\begin{gathered}
X=\tr_a\!\left[T_a(u)\,\Pi_a\,\widetilde\tau(u-i)\,\Th_a(u)\right],\\
\widetilde\tau(v)=\tr_b\!\left[T_b(v)\,\widetilde K_b\,\Th_b(v)\right],
\end{gathered}
\label{eq:nested}
\end{equation}
depicted diagrammatically in Fig.~\ref{fig:network}(a), where each of the two
double-row transfer matrices appears as a closed loop. All dependence on the choice of defect resides in two boundary matrices,
\begin{equation}
\begin{aligned}
\Pi_a&=\tfrac14\left(1-\bm\sigma_a\cdot\bm\sigma_0\right),\quad \widetilde K_b=1 &&\text{(impurity)},\\
\Pi_a&=\tfrac12\left(1-\sigma^z_a\right),\\
\widetilde K_b&=\mathrm{diag}\left[\Delta(h^2-\Delta^2+1),\,-h\right] &&\text{(field)}.
\end{aligned}
\label{eq:edgemats}
\end{equation}
Normalizing by a scalar $c_L$ fixed by the dimension of the occupied tower (given explicitly in Appendix~\ref{app:column}) yields the tower projector in the thermodynamic limit,
\begin{equation}
P=\lim_{L\to\infty}\frac{X}{c_L}.
\label{eq:P}
\end{equation}
For the field and $0<\Delta<\tfrac12$, $c_L$ vanishes at the single point $h=1/\Delta-\Delta$, where $P$ is defined by the limit in $h$.

Equation~\eqref{eq:nested} is our main result, and its boundary matrices have a clear physical interpretation. At $v=u$, the reflection matrix $K_a(v)$ degenerates to rank one, becoming proportional to $\Pi_a$, which is precisely the strong-defect projector Eq.~\eqref{eq:strong} with the auxiliary spin $a$ standing in for site $1$. Meanwhile, $\widetilde K_b$ serves as the reflection matrix for the shifted inner loop. In the impurity model, the outer spin $a$ already forms a singlet with site $0$, leaving the inner spin $b$ to pass through trivially so that $\widetilde K_b=1$ (Appendix~\ref{app:flat}). In the strong-defect limit $\gamma\to1$ ($u\to0$), $R_{a1}(0)$ reduces to a permutation exchanging $a$ and site $1$, and $X$ collapses back to the local operators Eq.~\eqref{eq:strong}. At finite coupling, the two nested transfer matrices dress those boundary projectors into an exact conserved operator.

\subsection{Bethe-Ansatz derivation and numerical checks}

Let $A(v)$ and $D(v)$ denote the two state-independent coefficient functions multiplying the shifted $\Q$-ratios in the $T$--$\Q$ relation. The cancellation leading to Eq.~\eqref{eq:TQ} rests solely on the condition $A(u)=0$. For every eigenstate containing the boundary root $\mu_b$, substituting the Bethe equation for $\mu_b$ yields (Appendix~\ref{app:flat})
\begin{equation}
\Lambda_k(u)\,\Lambda_k'(u-i)\simeq A'(u)\,D(u-i),
\label{eq:flat}
\end{equation}
where primes denote derivatives with respect to the spectral parameter. The derivative appears because $\Lambda_k(u-i)$ nearly vanishes on the occupied tower. Every bulk root, whether real or complex, drops out of the product, fixing the same asymptotic constant for the entire tower, while on the empty tower the product is exponentially suppressed. Notice that $\tau(u)\tau'(u-i)$ is built from commuting transfer matrices and commutes with $H$ even at finite $L$. Up to an overall constant, its matrix elements agree with $X$ near the left edge and differ only near the distant right boundary, so that both converge to the same projector Eq.~\eqref{eq:P}. Lacking a rigorous proof that the finite-size corrections to Eq.~\eqref{eq:flat} are uniformly small across the exponentially many eigenstates, we verify the flattening numerically.

Figure~\ref{fig:network}(c) plots the diagonal matrix elements of $X/c_L$ in the eigenbasis of Fig.~\ref{fig:network}(b), showing that all $2^{N-2}$ occupied-tower states collapse to $1$ and the remaining $3\times 2^{N-2}$ states collapse to $0$. In short chains we also determined the Bethe roots of all the eigenstates. The
boundary root is present in exactly the states that $X$ selects
(Appendix~\ref{app:num}). 

For longer chains where exact diagonalization is infeasible, we construct $X$ directly as a matrix-product operator (MPO) up to $L=200$ and test the defining relations of a conserved projector, $P^2=P$ and $[H,P]=0$. Both $\|P^2-P\|/\|P\|$ and $\|[H,P]\|/\|P\|$ decay exponentially with $L$, with the commutator shrinking by $\sqrt{r_+}$ per site (where $r_+<1$ is derived in Sec.~\ref{sec:length}) due to truncation of the exponential tail at the right edge. Except where the localization length is large (close to the threshold, or for weak fields with $\Delta$ close to $1$), both residuals reach machine precision by $L=100$ (Appendix~\ref{app:num}).

\subsection{Further edge charges}\label{sec:higher}

The two auxiliary spins in Eq.~\eqref{eq:nested} need not be spins $\frac12$. Fusing $n$ double rows with spectral parameters $v,v-i,\dots,v-(n-1)i$ gives a double row with auxiliary spin $n/2$, whose transfer matrix commutes with $\tau(v')$ for all $v'$ and hence with $H$. In the boundary field, the zero of the reflection matrix at $u$ can then be assigned to any of the $n$ spectral parameters. If it is assigned to the $p$-th one, the outer loop is evaluated at
\begin{equation}
u_p=u+i(p-1),\qquad p=1,\dots,n,
\label{eq:up}
\end{equation}
and the inner row at $u_p-i$. Nesting the two loops as before gives a conserved projector $P_{p,q}$ with $q=n+1-p$ and bond dimension $(n+1)^4$ (Appendix~\ref{app:higher}). The eigenstates and their Bethe roots do not depend on the auxiliary spins, but each
$P_{p,q}$ selects a different set of eigenstates. It is localized at the edge when
\begin{equation}
|p-q-2(1-\gamma)|<\min\!\left(1,\,\tfrac{\pi}{\theta}-n\right),\qquad n=p+q-1,
\label{eq:pq}
\end{equation}
where the minimum is $1$ for $\Delta\geq1$. For given $n$ at most one pair $(p,q)$ fulfills this condition. For $n=1$ it is $\gamma>\frac12$, and $P_{1,1}$ is the projector $P$ of Eq.~\eqref{eq:P}. For larger $n$, as long as $n\leq\pi/\theta-1$, the charge is localized for
\begin{equation}
h>h_n=\sin\theta\,\cot\frac{n\theta}{2},
\label{eq:hn}
\end{equation}
so that $h_1=h_{c,2}$ and $h_2=\Delta$. The only exceptions are the isolated fields $h_{n-2}, h_{n-4}, \ldots$, at which the pair $(p,q)$ changes. If $n$ lies between $\pi/\theta-1$ and $\pi/\theta$, the charge is localized only in a part of the range $h>1-\Delta$. The fields $h_n$ are those at which a string of $n$ flipped spins binds to the edge of the all-up background (Appendix~\ref{app:energy}). At $\Delta=\frac12$ there are two charges, $P_{1,1}$ and $P_{2,1}$, and their number grows as $\Delta\to1$. For $\Delta=\cos(\pi/m)$ with integer $m$, Eq.~\eqref{eq:pq} gives all the charges. For other $\Delta<1$ there are further charges with $n>\pi/\theta$, which contribute little to the edge memory (Appendix~\ref{app:higher}). For $\Delta\geq1$ every $n$ is allowed. For $\Delta=\cosh\eta>1$ there is also a second set at weak fields, $h<\sinh\eta\tanh(n\eta/2)$, which starts at $h_{c,1}$ for $n=1$. For the impurity with $\frac12\leq\Delta\leq1$ we find no further localized charge.
The impurity with $\Delta<\frac12$ and the gapped regime are discussed in
Sec.~\ref{sec:memory}.

These charges have a simple physical meaning. Read the spins one after another, starting at the edge, and count the down spins minus the up spins. In the Ising limit $\Delta\to\infty$ at fixed $\gamma$, $P_{p,q}$ is one if this count reaches $p$ before it reaches $-q$, and zero otherwise. For $p=q=1$ only the edge spin matters, and $P_{1,1}$ is the local projector $\frac12(1-\sigma^z_1)$ of Eq.~\eqref{eq:strong}. For $P_{2,1}$, an edge spin $\up$ gives zero and $\dn\dn$ gives one, while after $\dn\up$ the count is back at zero and the reading goes on.

In this limit, two antiparallel neighbors are exchanged only if the Ising energy does not change, that is, if the spins on the two sides of the pair are parallel to each other, as in $\dn\up\dn\dn\leftrightarrow\dn\dn\up\dn$. Such an exchange does not change the order in which the count reaches new values (here first $1$, then $2$), so that $P_{p,q}$ is conserved. At the edge, the exchange of the first two spins changes the energy by $2(h+\Delta)$ if the third spin is $\dn$, which is always large, and by $2|h-\Delta|$ if the third spin is $\up$. For $\gamma>\frac12$ the second energy grows with $\Delta$ as well, and the edge spin cannot flip. For $\gamma<\frac12$ it goes to zero, so that $\up\dn\up$ and $\dn\up\up$ are exchanged and $P_{1,1}$ is lost. $P_{2,1}$ is still conserved, because in both cases the count reaches $-1$ before $2$.

At finite $\Delta$ the charges selected by Eq.~\eqref{eq:pq} are dressed versions of these projectors. The fraction of eigenstates with $P_{p,q}=1$ is $q/(p+q)$ for every $\Delta$, the probability that a random sequence of spins reaches $p$ first (Appendix~\ref{app:higher}).

\section{Spatial extent of the charge}\label{sec:length}

Although Eq.~\eqref{eq:nested} nominally spans the entire chain, its nontrivial operator weight concentrates near the left boundary. The defect initializes a matrix on the two auxiliary spaces, which is then conjugated sequentially by the $R$ matrices of sites $1,2,\dots,L$. Because the auxiliary-spin singlet projector is a fixed point of this dressing that outputs only the identity on subsequent physical sites, all nontrivial Pauli strings arise from the orthogonal $15$-dimensional complement, which contracts exponentially from site to site whenever the mode is bound.

\subsection{MPO representation and site-by-site dressing}

Let us define the boundary matrix $M_0=\Pi_a\widetilde K_b$, which also acts on spin $0$ in the impurity problem. Outside $M_0$, Eq.~\eqref{eq:nested} contains only $R$ matrices. Since $R$ matrices acting on distinct physical sites and distinct auxiliary spaces commute, we can regroup the product site by site in the form
\begin{equation}
\begin{gathered}
X=\tr_{ab}\!\left[\mathsf R_L\cdots\mathsf R_2\mathsf R_1\,M_0\,\mathsf R_1^{\,T}\mathsf R_2^{\,T}\cdots\mathsf R_L^{\,T}\right],\\
\mathsf R_j=R_{aj}(u)R_{bj}(u-i),\quad\mathsf R_j^{\,T}=R_{bj}(u-i)R_{aj}(u).
\end{gathered}
\label{eq:Xab}
\end{equation}
Thus, $M_0$ is propagated outward from site $1$ to site $L$.

\begin{figure}[t]
\centering
\includegraphics{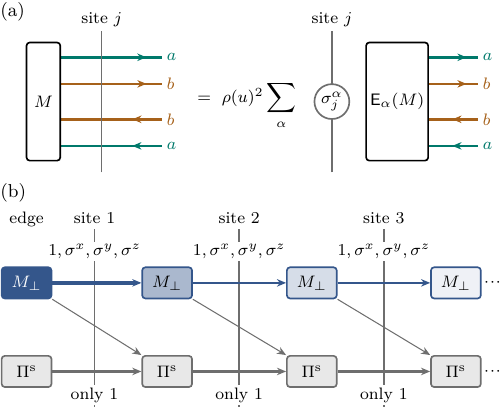}
\caption{Site-by-site dressing of the auxiliary matrix. (a) Conjugating $M$ by $\mathsf R_j$ and $\mathsf R_j^{\,T}$ and decomposing the result into the single-site Pauli basis defines the transfer maps $\E_\alpha$, Eq.~\eqref{eq:maps}. (b) Block structure of the propagation. The $15$-dimensional triplet complement $M_\perp$ (top) can emit arbitrary Pauli matrices while decaying by a factor $r_+$ per site. The singlet projector $\Pi^{\rm s}$ (bottom) is invariant under $\E_0$ and annihilated by $\E_{x,y,z}$. Leakage is one-way from $M_\perp$ into $\Pi^{\rm s}$ (thin arrows).}
\label{fig:dressing}
\end{figure}

Given the $4\times4$ auxiliary matrix $M$ arriving from site $j-1$, physical site $j$ enters solely through the conjugation $\mathsf R_j M\mathsf R_j^{\,T}$. Expanding this output in the single-site Pauli basis ($\sigma^0_j=1$, $\sigma^{x,y,z}_j$) defines four linear maps $\E_\alpha$ on the $16$-dimensional auxiliary matrix space [Fig.~\ref{fig:dressing}(a)],
\begin{equation}
\mathsf R_j\,M\,\mathsf R_j^{\,T}=\rho(u)^2\!\sum_{\alpha=0,x,y,z}\!\E_\alpha(M)\,\sigma^\alpha_j ,
\label{eq:maps}
\end{equation}
where $\rho(u)$ is a scalar normalization factor (Appendix~\ref{app:R}). Each insertion of $\sigma^\alpha_j$ applies $\E_\alpha$ to the auxiliary matrix before passing it to site $j+1$, with $\E_0$ generating the local identity. Notice that the maps $\E_\alpha$ are translationally invariant along the chain and, at fixed $u$, identical for both defects because they depend only on the bulk $R$ matrices.

Equation~\eqref{eq:maps} directly expands $X$ in the basis of Pauli strings. The coefficient of a given string, such as $\sigma^x_1\sigma^x_3$, is obtained by applying $\E_x$ at sites $1$ and $3$ and $\E_0$ everywhere else to $M_0$, and then taking $\tr_{ab}$ at the end. Since $M$ lives in a $16$-dimensional space, $X$ is an MPO of bond dimension $16$, matching the bond dimension observed numerically for Prosen's edge mode \cite{Prosen2026}.

\subsection{Singlet and triplet subspaces}

We now expand $M$ in the $16$ rank-one operators $|m\rangle\langle m'|$ formed from the singlet $|{\rm s}\rangle$ and triplet basis states $|{\up\up}\rangle$, $|{\dn\dn}\rangle$, and $|0\rangle=(|{\up\dn}\rangle+|{\dn\up}\rangle)/\sqrt2$ of the two auxiliary spins $a,b$. When the physical spin at site $j$ points up, the diagonal action on each basis matrix reads (Appendix~\ref{app:column})
\begin{equation}
\begin{gathered}
|m\rangle\langle m'|\ \to\ \rho(u)^2f_mf_{m'}\,|m\rangle\langle m'|+\dots,\quad f_{\rm s}=1,\\
f_{\up\up}=\frac1{h+\Delta},\quad f_{\dn\dn}=\frac1{\Delta-h},\quad f_0=f_{\up\up}f_{\dn\dn},
\end{gathered}
\label{eq:pair}
\end{equation}
where the ellipsis collects off-diagonal mixing into other basis matrices. For a down spin, $f_{\up\up}$ and $f_{\dn\dn}$ exchange roles. (For the impurity, $h$ here denotes the field corresponding to the same $\gamma$ via Eq.~\eqref{eq:map}.)

Because the spectral parameters of $a$ and $b$ differ by $i$, $R$-matrix fusion renders the singlet projector $\Pi^{\rm s}=|{\rm s}\rangle\langle{\rm s}|$ completely closed under the action of a single site, with unit prefactor and zero off-diagonal terms, satisfying
\begin{equation}
\E_0(\Pi^{\rm s})=\Pi^{\rm s},\qquad\E_x(\Pi^{\rm s})=\E_y(\Pi^{\rm s})=\E_z(\Pi^{\rm s})=0 .
\label{eq:singletmap}
\end{equation}
Decomposing $M=c\,\Pi^{\rm s}+M_\perp$, the singlet component propagates unchanged while emitting only identity operators on all remaining sites. Every one of the $15$ basis matrices spanning the orthogonal complement $M_\perp$ involves at least one triplet state and picks up at least one factor from $\{f_{\up\up},f_{\dn\dn},f_0\}$. All three have modulus strictly less than unity precisely in the bound-mode regime Eq.~\eqref{eq:threshold}. In particular, $f_{\dn\dn}=1/(\Delta-h)$ is the single-magnon decay factor encountered in Sec.~\ref{sec:defects}. Although $M_\perp$ can map into $\Pi^{\rm s}$ during dressing, Eq.~\eqref{eq:singletmap} forbids any reverse transition from $\Pi^{\rm s}$ back into $M_\perp$ [Fig.~\ref{fig:dressing}(b)]. Hence, any Pauli operator at a distant site $j$ must originate entirely from the decaying remnant of $M_\perp$.

\begin{figure}[t]
\centering
\includegraphics{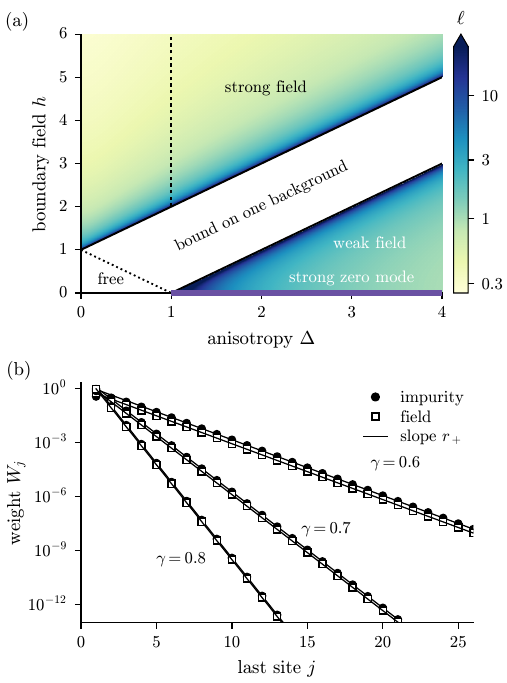}
\caption{Spatial localization of the edge charge. (a) Localization length $\ell=1/\ln(1/r_+)$ from Eq.~\eqref{eq:ratio} for the boundary field, diverging along the unbinding lines $h=\Delta\pm1$ (solid curves). No localized charge is produced by auxiliary spins $\frac12$ in the white region. In the part of this region above the dotted line ($h=1-\Delta$), the mode is bound only on the all-down background, and only charges with larger auxiliary spins are localized (Sec.~\ref{sec:memory}). An impurity defect with parameter $\gamma$ shares the same $\ell$ as the strong field mapped to the same $\gamma$ via Eq.~\eqref{eq:map}. The dashed line marks the isotropic chain $\Delta=1$, and the heavy segment at $h=0$ marks the strong zero mode. (b) Normalized weight $W_j$ of Pauli strings terminating at site $j$, computed from Eq.~\eqref{eq:nested} at $\Delta=1$ and $L=60$. Both defects display identical decay slopes matching Eq.~\eqref{eq:iso}.}
\label{fig:length}
\end{figure}

\subsection{Localization length}

To quantify the decay rate, we define $W_j$ as the normalized weight of all Pauli strings whose rightmost nontrivial operator sits at site $j$, i.e., the sum of their squared coefficients divided by the total squared norm of all strings. Rather than enumerating exponentially many strings, we evaluate $W_j$ by propagating two copies of $M_0$ in parallel under the superoperator
\begin{equation}
\mathbb D=\sum_{\alpha=0,x,y,z}\E_\alpha\otimes\E_\alpha ,
\label{eq:D}
\end{equation}
which sums identically matched Pauli insertions on both copies at every site prior to $j$ (Appendix~\ref{app:column}). Because $\Pi^{\rm s}$ yields only the identity, a string stays active only as long as both copies carry weight in $M_\perp$. Asymptotically, each site attenuates $W_j$ by the leading eigenvalue $r_+$ of $\mathbb D$ restricted to the triplet sector,
\begin{equation}
W_j\propto r_+^{\,j}=e^{-j/\ell},
\label{eq:Wj}
\end{equation}
which defines the localization length $\ell=1/\ln(1/r_+)$ with
\begin{equation}
\begin{split}
r_+&=\frac{h^2+\Delta^2+1+\sqrt{\mathcal R}}{2(h^2-\Delta^2)^2},\\
\mathcal R&=(h^2+\Delta^2-1)^2+8\Delta^2(h^2-\Delta^2+1)^2 .
\end{split}
\label{eq:ratio}
\end{equation}
The exact form of $r_+$ reflects both the diagonal attenuation factors Eq.~\eqref{eq:pair} and the exchange-induced mixing among the three triplet states.

Because $\mathbb D$ depends solely on bulk $R$ matrices evaluated at $u$ and $u-i$, the boundary matrix $M_0$ affects only the overall amplitude of $M_\perp$, leaving the asymptotic decay factor $r_+$ completely independent of defect type at fixed $\gamma$. This universality is confirmed numerically in Fig.~\ref{fig:length}(b) for three values of $\gamma$ in the isotropic chain. For an impurity defect, one simply substitutes into Eq.~\eqref{eq:ratio} the equivalent field $h$ determined by the same $\gamma$ in Eq.~\eqref{eq:map}.

As proved in Appendix~\ref{app:column}, $r_+<1$ holds over precisely the bound-mode parameter regime Eq.~\eqref{eq:threshold}. 
In the isotropic chain ($\Delta=1$), Eq.~\eqref{eq:ratio} simplifies to
\begin{equation}
r_+=\frac{2h^2+1}{(h^2-1)^2},
\label{eq:iso}
\end{equation}
whereas at the free-fermion point ($\Delta=0$) it reduces to $r_+=1/h^2$, reproducing the orbital decay of Eq.~\eqref{eq:orbital}. Figure~\ref{fig:length}(a) maps $\ell$ across the $(h,\Delta)$ plane. Deep in the strong-defect limit, $\ell$ drops below one lattice spacing. As $h\to\Delta\pm1$ ($\gamma\to\frac12$), $\ell$ diverges inversely with distance to the phase boundary, where the mode unbinds from the all-up background while the bulk itself remains completely unaffected. Conversely, crossing the bulk transition at $\Delta=1$ produces no singularity whatsoever in $\ell$ (dashed line).

One might ask whether localization requires a nonzero excitation energy for emptying the bound mode. In the gapless XXZ regime, this binding energy is given by
\begin{equation}
E_b=\frac{\sin\theta}{\theta}\,\frac{2\pi}{\sin\pi\gamma}
\label{eq:Eb}
\end{equation}
for both defects (Appendix~\ref{app:energy}), recovering the known expressions at $\Delta=1$ ($\sin\theta/\theta=1$) \cite{Kattel2024,Pasnoori2023} and for the $\Delta=0$ impurity \cite{KattelXX2024}. Energy protection is nonetheless irrelevant to the localization of $Q$. Because $Q$ is constructed entirely from $\tau(v)$, it commutes with $\tau(v)$ for all $v$ and with every higher Hamiltonian in the open-chain integrable hierarchy. (Whereas the periodic Heisenberg chain allows the scalar chirality $\bm\sigma_j\cdot(\bm\sigma_{j+1}\times\bm\sigma_{j+2})$ \cite{Tsvelik1990,Wei2024}, the lowest higher-order charge compatible with open boundaries contains next-nearest-neighbor exchange, four-spin couplings, and boundary terms \cite{Grabowski1996}.) Adding this higher charge to $H$ with weight $\lambda$ leaves $Q$ and $\ell$ strictly untouched while shifting $E_b$ linearly downward. In the gapless regime, $E_b$ passes through zero before the bulk ground state changes (Appendix~\ref{app:energy}), so beyond that crossing the mode is empty in the ground state while $Q$ remains identically localized at the boundary. Thus, its stability derives purely from integrability, i.e., conservation under $\tau(v)$, independent of energetics.

Finally, because nothing in the derivation of Eq.~\eqref{eq:nested} assumes real $h$, the construction carries over directly to non-Hermitian boundary fields. Localization still holds for $|h-\Delta|>1$, albeit with a decay factor modified from Eq.~\eqref{eq:ratio} (Appendix~\ref{app:column}). At $\Delta=1$, this becomes $\mathrm{Re}(1/h)<\frac12$, so that an imaginary part of $1/h$, however large, does not affect the condition and preserves the two-tower structure (left open in Ref.~\cite{KattelPT2023}), with $\ell\sim|h|^{-4}$ at small $|h|$. For a purely imaginary field $h=\pm i\kappa$, the charge localizes whenever $\kappa>\sqrt{1-\Delta^2}$ for $\Delta<1$ and for all $\kappa>0$ when $\Delta\geq1$, consistent with earlier analyses of non-Hermitian bound states \cite{Buca2020,KattelPT2023,WangHR2023}. Physically, this case describes the no-click trajectory of a chain undergoing continuous weak measurement of its edge spin \cite{Daley2014}, where a detector clicking at rate $\Gamma$ when site $1$ points up adds $-i\Gamma(1+\sigma^z_1)/4$ to $H$ (giving $\kappa=\Gamma/4$) and keeps an initially occupied bound mode occupied until the first click.

\section{Memory of the edge}\label{sec:memory}

\subsection{Infinite-temperature autocorrelation}

Consider an edge operator $O$ normalized under the Hilbert-Schmidt inner product $(A|B)=2^{-N}\Tr(A^\dagger B)$ such that $(O|O)=1$. Its infinite-temperature autocorrelation $C_O(t)=(O|O(t))$ quantifies the surviving fraction of the initial signal at time $t$. By Mazur's inequality \cite{Mazur1969,Suzuki1971}, any conserved charge $Q$ bounds the long-time average from below as
\begin{equation}
D_O=\lim_{T\to\infty}\frac1T\int_0^T\!dt\,C_O(t)\ \geq\ \frac{|(O|Q)|^2}{(Q|Q)} ,
\label{eq:mazur}
\end{equation}
where the thermodynamic limit $N\to\infty$ is taken before $T\to\infty$. Extensive conserved charges contribute only $O(1/L)$ to the right-hand side, whereas our edge charge yields a strictly finite lower bound.

For the edge spin $Z=\sigma^z_1$ (boundary field) and the normalized boundary bond $B=\bm\sigma_0\cdot\bm\sigma_1/\sqrt3$ (impurity), the overlaps follow directly by inserting $O$ into the tensor network of Fig.~\ref{fig:network}(a) and tracing out all other sites (Appendix~\ref{app:overlap}). For the field, we obtain the profile across all sites of the chain,
\begin{equation}
(\sigma^z_j|Q)=-(1-r_z)\,r_z^{\,j-1},\qquad r_z=\frac{h^2+\Delta^2}{(h^2-\Delta^2)^2},
\label{eq:spin}
\end{equation}
with $(Q|Q)=1$, so the Mazur bound for $Z$ is simply $(1-r_z)^2$. For the isotropic impurity chain, the bond bound evaluates to
\begin{equation}
\frac{(B|Q)^2}{(Q|Q)}=\frac{(2\gamma-1)^2(1+\gamma-\gamma^2)^2}{\gamma^6(2-\gamma)^4}.
\label{eq:bond}
\end{equation}
Equation~\eqref{eq:spin} has a direct physical interpretation. Relative to the empty tower, the probability of finding spin $j$ pointing down in the occupied tower is enhanced by $(1-r_z)\,r_z^{\,j-1}$. Summing over $j\geq1$ yields unity, showing that the bound mode carries exactly one excess flipped spin, with a fraction $1-r_z$ concentrated on site $1$. (The general $\Delta\neq1$ expression for the bond overlap is given in Appendix~\ref{app:overlap}.) Both bounds approach $1$ as $\gamma\to1$, where the edge operators themselves commute with $H$. At $\Delta=1$, Eqs.~\eqref{eq:iso} and~\eqref{eq:bond} agree identically with the decay factor and bond overlap reported by Prosen \cite{Prosen2026}. Comparing our MPO directly against the discrete-time circuit operator of Ref.~\cite{Prosen2026} (with Trotter step $\tau\to0$) on a $60$-site chain, we find that their normalized overlap differs from $1$ by $O(\tau^2)$ and extrapolates to unity at $\tau=0$ (Appendix~\ref{app:num}), confirming that the two operators coincide.

\begin{figure*}[t]
\centering
\includegraphics[width=\textwidth]{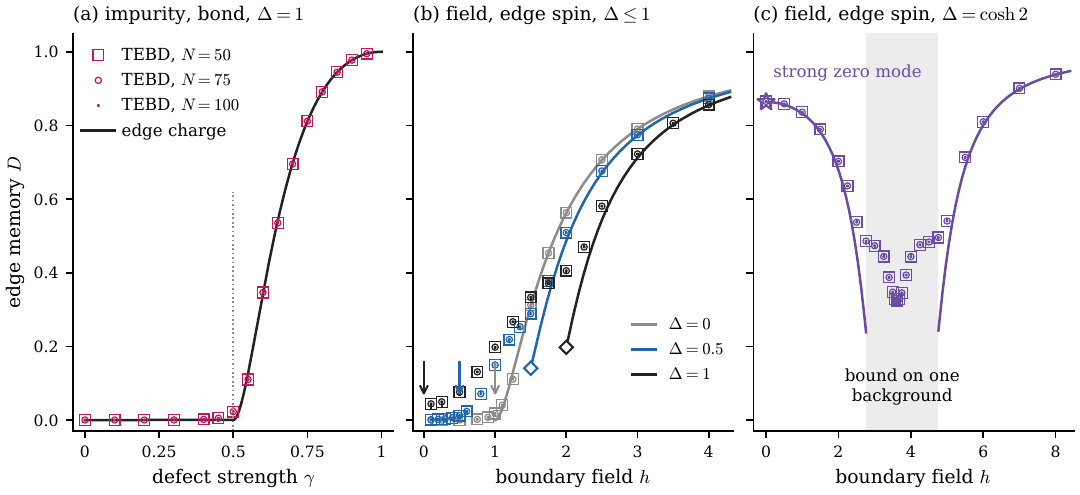}
\caption{Edge memory versus defect strength. (a) Impurity-chain bond $B$ at $\Delta=1$, with the threshold $\gamma=\frac12$ as a dotted line. (b) Edge spin $Z$ for a boundary field at $\Delta=0$, $0.5$, and $1$. (c) Edge spin $Z$ in the gapped regime, $\Delta=\cosh2\simeq3.76$, where $Q$ is localized for both weak and strong fields. Solid curves show the analytical bounds from Eqs.~\eqref{eq:bond} and~\eqref{eq:spin}, while open diamonds in (b) indicate the threshold limits as $h\to h_{c,2}^+$. Squares, circles, and dots are averages of the autocorrelation over $8\leq t\leq10$ for $N=50$, $75$, and $100$, computed as in Fig.~\ref{fig:memory} with $\chi=128$ and cutoff $10^{-10}$. The time step is $\delta t=0.125$ in (a) (reduced to between $0.1$ and $0.03125$ for $\gamma\geq0.8$), $0.2$ in (b), and $0.1$ in (c). The thin bar on each dot extends to the average over $12\leq t\leq16$ for $N=100$. Arrows in (b) indicate $h=1-\Delta$. The mode is bound only on the all-down background in the shaded region of (c) and, for $\Delta=0.5$ and $1$, between the arrow and the diamond of the same color in (b). The star marks the strong zero mode at $h=0$.}
\label{fig:strength}
\end{figure*}

Figure~\ref{fig:strength} benchmarks Eqs.~\eqref{eq:spin} and~\eqref{eq:bond} against the time evolution of chains of up to $100$ spins (Appendix~\ref{app:num}). Away from the thresholds, the single-charge Mazur bound essentially saturates the observed long-time memory. 
Near the thresholds, the averages for the edge spin with $\Delta>0$ lie above the curves, because the further charges of Sec.~\ref{sec:higher} contribute as well, as shown below. For the impurity at $\Delta=1$ and for the edge spin at $\Delta=0$, where we find no further charges, small deviations close to the threshold are due to the finite evolution time, since the relaxation slows down as the localization length grows.  
For $\Delta\leq1$ and $J_d<J_c$, the impurity bond autocorrelation decays completely to zero [Fig.~\ref{fig:memory}(b)], consistent with full Kondo screening by the bulk. For $\Delta>1$ a small part remains, because the charge $Q_{1,1}Q_{2,2}$ discussed below also overlaps with $B$.

In contrast, the edge spin under a boundary field retains a finite, smaller plateau even below $h_{c,2}$ [Fig.~\ref{fig:memory}(c)]. The averages for $N=50$, $75$, and $100$ agree within $10^{-5}$ and drop to zero only below $h=1-\Delta$ [Fig.~\ref{fig:strength}(b); other values of $\Delta$ in
Appendix~\ref{app:num}].

The single-magnon picture clarifies this intermediate window. On an all-up background, a boundary spin flip binds for $|h-\Delta|>1$, whereas on an all-down background the field and missing Ising bond reinforce each other, binding a flipped spin whenever $h+\Delta>1$ \cite{Skorik1995}. For $h>h_{c,2}$ or $h<h_{c,1}$, a flipped spin is thus bound on both backgrounds.
Between $|1-\Delta|$ and $1+\Delta$, it is bound only on the all-down background.
Counted from the all-up state, the root $\mu_b$ then no longer occurs on its own,
but only in higher-order boundary strings $\mu_b,\mu_b+i,\dots$
(Appendix~\ref{app:energy}). The states with such a string still form a separate
tower, as in the thermodynamics of the impurity \cite{Zhakenov2025,Zhakenov2026}.
Our construction with auxiliary spins $\frac12$ does not detect this tower, and
$r_+>1$.

\begin{figure}[t]
\centering
\includegraphics{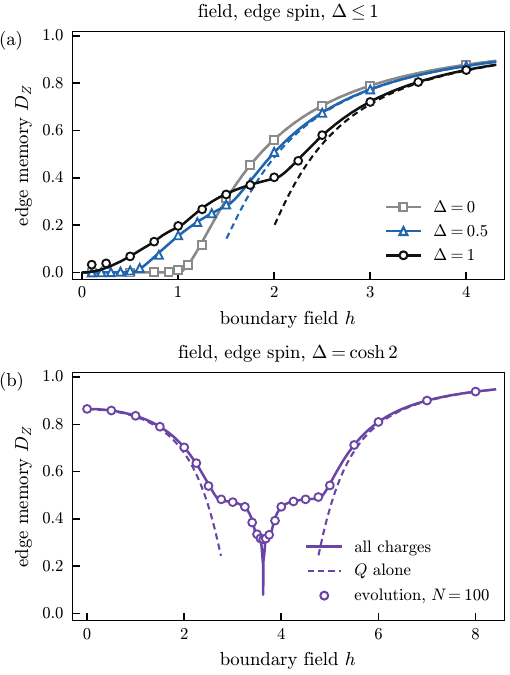}
\caption{Edge-spin memory from all edge charges for (a) $\Delta=0$, $0.5$, and $1$ and (b) $\Delta=\cosh2$. Solid curves show the Mazur bound with all charges, Eq.~\eqref{eq:sum}, and dashed curves the contribution of $Q$ alone. Symbols are averages of $C_Z(t)$ over $12\leq t\leq16$ for $N=100$, from the runs of Fig.~\ref{fig:strength}. At $\Delta=1$ with $h\leq0.5$ and close to $h=\sinh2$ in (b), $C_Z(t)$ is still decreasing at $t=16$.}
\label{fig:charges}
\end{figure}

The residual edge-spin plateau in this window, including the shaded region of Fig.~\ref{fig:strength}(c) for $\Delta>1$, is carried by the charges of Sec.~\ref{sec:higher} with larger auxiliary spins, which remain localized (except at $h=\sinh\eta$, where the bound vanishes and $C_Z(t)$ is still decreasing at the longest times). When the single flipped spin unbinds from the all-up background at $h_{c,2}$, for $\Delta\geq\frac12$ a pair of flipped spins is still bound there down to $h=\Delta$, and $P_{2,1}$ takes the place of $P_{1,1}$. It projects onto the eigenstates that contain both $\mu_b$ and $\mu_b+i$, one third of the spectrum (Appendix~\ref{app:num}). The overlaps of the charges with the edge spin are
\begin{equation}
\begin{gathered}
(\sigma^z_1|P_{p,q})=-\frac{q\,U_p+p\,V_q}{(p+q)^2},\qquad (P_{p,q}|P_{p,q})=\frac{q}{p+q},\\
U_p=1-\frac{\sin^2\theta(1-\gamma)}{\sin^2\theta(p-1+\gamma)},\quad
V_q=1-\frac{\sin^2\theta(1-\gamma)}{\sin^2\theta(q+1-\gamma)} .
\end{gathered}
\label{eq:zpq}
\end{equation}
They are derived in Appendix~\ref{app:higher}. Here $U_p$ is the probability to find the edge spin flipped in the bound string of
$p$ flipped spins on the all-up background, and $V_q$ is the same for $q$ up spins
on the all-down background. For $p=q=1$ the overlaps reduce to Eq.~\eqref{eq:spin}
at $j=1$. For $\Delta=\frac12$ and $\frac12<h<3/2$ only $P_{2,1}$ is localized, and the Mazur bound is
\begin{equation}
D_Z\geq\frac{(U_2+2V_1)^2}{18}.
\label{eq:half}
\end{equation}
When several charges are localized, their contributions can be summed in closed form, Eq.~\eqref{eq:sum}. The result is compared with the time evolution of chains of $100$ spins in Fig.~\ref{fig:charges}. It follows the edge memory on both sides of $h_{c,2}$, and in the gapped regime also between $h_{c,1}$ and $h_{c,2}$. For example, at $\Delta=1$ and $h=2$ the charge $Q$ alone gives $0.198$ (in the limit $h\to2^+$), all charges together give $0.396$, and the time evolution gives $0.403$.

The difference between the two backgrounds also governs the limit $h\to h_{c,2}^+$ from above. For the impurity, a flipped spin unbinds from both backgrounds at the same coupling $J_c$, so Eq.~\eqref{eq:bond} vanishes as $(\gamma-\frac12)^2$ at $\Delta=1$. For the boundary field with $\Delta>0$, however, Eq.~\eqref{eq:spin} stays strictly positive right up to the threshold (open diamonds in Fig.~\ref{fig:strength}(b)). Notice that $r_z$ is simply the average of the up-background and down-background decay rates $1/(h-\Delta)^2$ and $1/(h+\Delta)^2$, and at $h=\Delta+1$ only the first reaches unity. At $\Delta=1$ and $h=2$, for instance, $r_z=(1+1/9)/2=5/9$, giving a finite bound $(1-r_z)^2=(4/9)^2\simeq0.198$ (of the previous paragraph) despite the diverging localization length.

For the impurity, too, $Q$ is not always the only charge. At the free-fermion point $\Delta=0$, two boundary orbitals bind simultaneously, one below and one above the band, with separately conserved occupations $n_-$ and $n_+$. Since our operator tracks only $P=n_-(1-n_+)$, it captures a fraction of the bond memory rising from $2/3$ at threshold to $1$ as $J_d\to\infty$. The rest is carried by a second charge, $n_+(1-n_-)$, which follows from the same construction. Rotating every second spin by $\pi$ about the $z$ axis turns $H$ into $-H$ with $\Delta$ replaced by $-\Delta$ and exchanges the two orbitals, so that the second charge is the projector $P$ of the rotated chain. For $\Delta\neq0$ the rotated chain gives a second charge in the same way. With auxiliary spins $\frac12$ or $1$ it is localized if Eq.~\eqref{eq:threshold} holds with $-\Delta$ in place of $\Delta$, that is, for $\Delta<\frac12$ and
\begin{equation}
J_d>\frac{\sqrt2\,(1-\Delta)^{3/2}}{1-2\Delta}
\label{eq:second}
\end{equation}
(Appendix~\ref{app:higher}). For a strong impurity it mainly distinguishes the triplet state of spins $0$ and $1$ with $S^z=0$ from the other two triplet states. Likewise, in the gapped regime ($\Delta>1$), the anisotropic part of the boundary bond, $B_{\rm an}=(2\sigma^z_0\sigma^z_1-\sigma^x_0\sigma^x_1-\sigma^y_0\sigma^y_1)/\sqrt6$, has negligible overlap with $Q$ yet retains finite infinite-temperature memory (Appendix~\ref{app:overlap}). For $\frac12\leq\Delta\leq1$ this memory vanishes, and
for smaller $\Delta$ it is carried by the second charge above. Because the first bond of a clean open chain without an impurity displays the same finite memory for $\Delta>1$, this points to an additional edge-localized charge intrinsic to the gapped chain that is even under spin flip. It is the product $Q_{1,1}Q_{2,2}$ with $Q_{p,p}=2P_{p,p}-1$, the charges of Sec.~\ref{sec:higher} for $h\to0$ (Appendix~\ref{app:higher}). Each factor is odd under spin flip, so that the product is even. For the first bond without an impurity, it gives the Mazur bound $0.329$ for $\Delta=\cosh2$ and $0.191$ for
$\Delta=\cosh1$, compared with $0.343$ and $0.195$ from the time evolution.

\subsection{Leakage under local pulses}\label{sec:leakage}

\begin{figure}[t]
\centering
\includegraphics{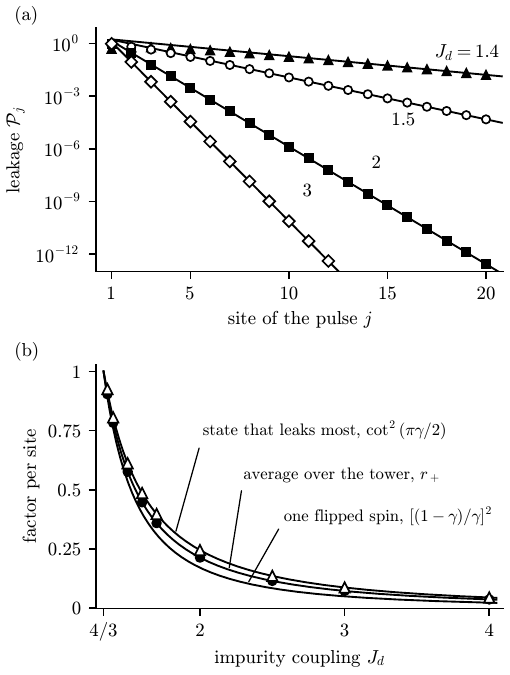}
\caption{Leakage probability induced by a local $\pi$ pulse at site $j$ for the isotropic impurity chain. (a) Tower-averaged probability of leaving the occupied tower, computed from the MPO representation of $X$ at $L=200$. Solid lines show the analytical slope $r_+$ from Eq.~\eqref{eq:iso} with vertically fitted amplitudes. (b) Asymptotic per-site decay factor far from the edge. Curves denote closed-form predictions, circles show tower averages ($L=200$), and triangles the largest leakage of any state in the occupied tower, superpositions included ($L=200$). The latter is the squared operator norm of $[U_j,P]$, which we obtain from a variational MPS calculation with bond dimension $40$. Its factor is averaged over even and odd sites}.
\label{fig:leakage}
\end{figure}

For a practical edge memory, the stored bit must also resist local disturbances away from the boundary. Let us consider a brief local unitary pulse $U_j$ acting on site $j$. Because $[H,P]=0$, excitations launched by $U_j$ scatter off the edge at later times without changing the occupation, so that any loss of the stored bit occurs strictly during the pulse itself. Averaged over random initial states inside the occupied tower, the leakage probability into the empty tower is given by
\begin{equation}
\mathcal P_j=\frac{\|(1-P)U_jP\|^2}{\|P\|^2}=\frac{\|[U_j,P]\|^2}{2\|P\|^2},
\label{eq:leak}
\end{equation}
with $\|A\|^2=(A|A)$. Since $U_j$ commutes with every term of $P$ acting trivially on site $j$, $\mathcal P_j$ directly probes the local operator weight of $P$ at site $j$, which scales as $r_+^{\,j}$ by Eq.~\eqref{eq:Wj}.

Figure~\ref{fig:leakage}(a) verifies this scaling for the isotropic impurity chain using the MPO for $X$ ($L=200$) under a $\pi$ rotation of spin $j$. By $\mathrm{SU}(2)$ invariance of $Q$ at $\Delta=1$, the rotation axis drops out, while a smaller angle $\varphi$ simply multiplies $\mathcal P_j$ by $\sin^2(\varphi/2)$. 
Deep into the bulk, $\mathcal P_j$ decays geometrically with ratio $r_+$ per site,
thereby confining vulnerability to a finite neighborhood of the boundary regardless of $L$, although that neighborhood broadens near $J_c$. 

For $\Delta\neq1$ or in the boundary-field problem, leakage depends on the rotation axis. A $\pi$ rotation about $z$ leaves $\sigma^z_1$ untouched and triggers far less leakage at the boundary than an $x$ rotation ($0.20$ versus $0.88$ at $\Delta=1$, $\gamma=0.7$). Away from the edge, however, both decay at the same asymptotic rate $r_+$ per site, a scaling confirmed for the impurity, for strong and weak fields in both bulk regimes, and for the strong zero mode at $h=0$ (Table~\ref{tab:leaklong}).

Individual eigenstates exhibit varying sensitivities depending on bulk magnon density. In the single-magnon sector, the unique occupied-tower state has leakage tracking the bare bound-state probability $[(1-\gamma)/\gamma]^{2j}$, whereas additional flipped spins dress the bound mode and slow the tower-averaged decay to $r_+$. Even the most fragile state, superpositions of eigenstates included, remains exponentially protected (Appendix~\ref{app:num}), with worst-case leakage decaying as $\cot^2(\pi\gamma/2)$ per site [Fig.~\ref{fig:leakage}(b)]. 
This same factor governs the finite-size convergence of the ground-state boundary root to Eq.~\eqref{eq:root} as $L$ increases (Appendix~\ref{app:energy}). All three decay factors, namely single-magnon, worst-case, and tower-averaged, converge to unity at the threshold $\gamma=\frac12$.

\section{Zero-field limit and the strong zero mode}\label{sec:szm}

In the gapped XXZ regime ($\Delta>1$), a boundary mode binds not only at strong fields $h>h_{c,2}$ but also at weak fields $h<h_{c,1}$ \cite{Kapustin1996,Pasnoori2025,Pasnoori2026}, with excitation energy inside the bulk gap. Equations~\eqref{eq:nested}, \eqref{eq:ratio}, and~\eqref{eq:spin} remain valid verbatim \footnote{Since the boundary root is shifted by $\pi/(2\eta)$, the special point is now $u=-i(1-\gamma)-\pi/(2\eta)$.}. The weak-field window reaches all the way to $h=0$, restoring global spin-flip symmetry $F=\prod_j\sigma^x_j$.

As $\Delta\to\infty$, spin $1$ freezes and the charge reduces to $-\sigma^z_1$, which is odd under $F$. This parity property persists throughout $\Delta>1$ in the thermodynamic limit (Appendix~\ref{app:overlap}),
\begin{equation}
FQF=-Q .
\label{eq:flip}
\end{equation}
Because $Q$ commutes with $H$ and anticommutes with $F$, it maps every eigenstate of definite spin-flip parity to an orthogonal degenerate partner of opposite parity, fulfilling the defining criterion of a strong zero mode. Up to an overall sign, $Q$ at $h=0$ coincides with Fendley's strong zero mode \cite{Fendley2016} (also recoverable from transfer-matrix derivatives \cite{Vernier2024}). Its Pauli-string coefficients agree identically on the first five sites, and the closed-form strong zero mode reproduces the same decay rate (Appendix~\ref{app:overlap}). Equation~\eqref{eq:spin} gives an edge-spin overlap of magnitude $1-\Delta^{-2}$, while Eq.~\eqref{eq:ratio} reduces at $h=0$ to
\begin{equation}
r_+=\frac{1+\Delta^2+(\Delta^2-1)\sqrt{1+8\Delta^2}}{2\Delta^4} .
\label{eq:szm}
\end{equation}
Approaching the isotropic point, the localization length diverges as $\ell\simeq3/(\Delta^2-1)^2$, signaling the destruction of the strong zero mode at $\Delta=1$.

From this perspective, the strong zero mode is a special zero-field instance of the bound-mode occupation operator. Switching on $h>0$ breaks spin-flip symmetry and splits the paired levels without erasing the charge [Fig.~\ref{fig:strength}(c)]. For the impurity defect, $Q$ is even under $F$ and acts between towers of unequal dimension (with a ratio of $1$ to $3$), so that it does not pair any levels. Persistent edge memory thus stems from the existence of the bound mode itself, independent of spectral degeneracy. One caveat distinguishes this memory from a qubit. Because $Q$ commutes with $H$ while no local operator toggles the occupation without dephasing, superpositions of the two towers lose phase coherence and only a classical bit is preserved.

In the gapped regime, the impurity chain has a strong zero mode in addition to $Q$. The two are different operators. $Q$ tells the two towers apart, while the strong zero mode $\Psi$ pairs the levels inside each tower. It follows from the transfer matrix~\eqref{eq:tau} at $v=\pi/(2\eta)$ when $\sigma^z_a$ is inserted into the trace,
\begin{equation}
\Psi\propto\lim_{L\to\infty}\tr_a\!\left[\sigma^z_a\,T_a(v)K_a(v)\Th_a(v)\right]_{v=\pi/(2\eta)},
\label{eq:Psi}
\end{equation}
with the normalization $\Psi^2=1$. The inserted matrix changes only the reflection at the distant end. Therefore $\Psi$ commutes with $H$ up to terms at that end, and these vanish for $L\to\infty$ because $\Psi$ is localized at the impurity. If all spins are flipped, the auxiliary spin included, the $R$ matrices do not change, but $\sigma^z_a$ changes its sign. Hence $F\Psi F=-\Psi$, and as for $Q$ at zero field, $\Psi$ maps every eigenstate to a partner with the same energy and opposite parity. The partner lies in the same tower, because $\Psi$ also commutes with $Q$. Unlike $Q$, the strong zero mode exists for every coupling $J_d$, and for $\gamma=0$ it is Fendley's operator (Appendix~\ref{app:overlap}).

\section{Discussion}\label{sec:discussion}

Our construction explains all the empirical features of Prosen's edge mode \cite{Prosen2026}. Its onset at $J_d=4/3$ reflects the binding threshold of the impurity mode, the ratio of $1$ to $3$ between the degeneracies of its two eigenvalues reflects the singlet-triplet splitting of spins $(0,1)$, and the bond dimension $16$ follows directly from two auxiliary spin-$\frac12$ lines crossing each site twice. More broadly, our results embed the strong zero mode in a wider family of localized conserved edge charges that require neither a bulk gap nor level pairing, making the boundary of a clean integrable spin chain behave much like a localized integral of motion in a many-body localized phase \cite{Huse2014}.

Several mathematical gaps remain open for rigorous proof. While the Bethe equation of $\mu_b$ explains eigenvalue flattening across the occupied tower for both defects and all $\Delta$, we lack an analytical bound ensuring that the finite-size corrections remain uniformly small over all $2^N$ states simultaneously, relying instead on our numerical benchmarks. Similarly, one step in the derivation of Eq.~\eqref{eq:ratio} (Appendix~\ref{app:column}), namely verifying that contributions involving three or four triplet states in $W_j$ decay subdominantly, has been checked numerically over a broad grid of $(h,\Delta)$ without a closed proof, and the exact identification of $Q$ with the operator of Ref.~\cite{Prosen2026} rests on numerical overlap extrapolation. For the charges with larger auxiliary spins, the localization range Eq.~\eqref{eq:pq} is proved at $\Delta=1$ and for $n=1$. For $\Delta\neq1$ and $n\geq2$ it is established numerically, and so is, for all $n$, the smallness of the corrections in almost every eigenstate (Appendix~\ref{app:higher}).

The charges with larger auxiliary spins are only outlined here and deserve a study
of their own. They detect bound states of several flipped spins, and their products,
such as $Q_{1,1}Q_{2,2}$ in the gapped chain, are conserved and localized as well.
It would be interesting to find out whether these charges and their products account
for the memory of every operator near the edge. Another question is how they are
related to the towers with higher-order boundary strings in the thermodynamics of
the impurity \cite{Zhakenov2025,Zhakenov2026}.

Since our derivation requires only a reflection matrix $K_a(v)$ that drops in rank to a boundary projector at some spectral parameter $u$, which in turn fixes $\widetilde K_b$ via the reflection relation Eq.~\eqref{eq:edgefactor}, the method should generalize naturally to other integrable boundaries. A spin-$\frac12$ impurity attached to a spin-$s$ chain, which exhibits an analogous tower decomposition \cite{Zhakenov2026}, is an immediate candidate. Two further directions are left for future work, namely quantifying the lifetime of these edge charges under weak integrability breaking, parallel to prethermal analyses of strong zero modes \cite{Kemp2017,Else2017}, and investigating whether boundary bound modes in integrable quantum field theories \cite{GhoshalZamolodchikov1994,Skorik1995,Pasnoori2020,Pasnoori2022,Kattel2026} likewise generate localized conserved edge charges.

\section{Conclusions}\label{sec:conclusions}

In this work, we have constructed the conserved operator measuring the occupation of a boundary bound mode in the open XXZ chain with either a coupled spin-$\frac12$ impurity or a longitudinal boundary magnetic field. Nesting two double-row transfer matrices evaluated at $u$ and $u-i$ turns the formally nonlocal tower projector into a bond-dimension-$16$ matrix-product operator whose weight decays exponentially into the bulk, with a localization length that depends on the defect only through $\gamma$ and diverges at the unbinding threshold. The resulting edge charge provides exact Mazur bounds on infinite-temperature boundary autocorrelations, ensures exponential suppression of leakage from distant local pulses, and unifies Prosen's isotropic impurity edge mode with Fendley's gapped strong zero mode. Larger auxiliary spins extend the construction to further edge charges, which account for the edge-spin memory at intermediate boundary fields. Thus, these results show that long-lived classical memory at the boundary of an integrable chain is fundamentally tied to the binding of an edge mode and holds across both gapless and gapped regimes.

\medskip
\textit{Note added.} While this manuscript was being prepared, Ref.~\cite{Pozsgay2026}
appeared, presenting related transfer-matrix constructions of Prosen's boundary
charge and of conserved charges for integrable boundary impurities in XXX and
XXZ chains. In the regimes where the constructions overlap, the results agree.

\medskip

\begin{acknowledgments}
P.K. acknowledges support from the Swiss National Science Foundation under Grant No.~200020-219400. We are grateful to J.~H. Pixley for his contributions to closely related projects and for many valuable discussions. We also thank Toma\v{z} Prosen and Paul Fendley for insightful discussions. We used Anthropic's Claude Opus 5.5, 5.6 and OpenAI's ChatGPT-6.2 Astra to check the manuscript and refine its presentation. We developed the main analytical derivations, verified the AI-assisted results, and take full responsibility for the content of the manuscript.
\end{acknowledgments}

\appendix

\section{$R$ matrix, reflection matrices, and Hamiltonian}\label{app:R}

The scattering of the auxiliary spin off a site is described by the six-vertex matrix
\begin{equation}
R(v)=\begin{pmatrix}a(v)&0&0&0\\0&b(v)&1&0\\0&1&b(v)&0\\0&0&0&a(v)\end{pmatrix},
\end{equation}
with $a(v)=\phi(v+i)/\phi(i)$, $b(v)=\phi(v)/\phi(i)$, and $\phi(v)=\sinh(\theta v)/\theta$, which becomes $\phi(v)=v$ in the isotropic chain. The identity $\phi(x+y)\phi(x-y)=\phi(x)^2-\phi(y)^2$ gives two relations that will be needed below,
\begin{equation}
a(v)\,a(-v)=\rho(v),\qquad a(v)^2-b(v)^2=\frac{\phi(2v+i)}{\phi(i)},
\label{eq:weights}
\end{equation}
where $\rho(v)=1-b(v)^2$. The matrix is a permutation at $v=0$ and $-2$ times the singlet projector at $v=-i$. It satisfies the Yang--Baxter equation
\begin{equation}
\begin{aligned}
&R_{12}(v-w)R_{13}(v)R_{23}(w)\\
&\quad=R_{23}(w)R_{13}(v)R_{12}(v-w),
\end{aligned}
\label{eq:ybe}
\end{equation}
where the indices name the two spins on which the matrix acts, and the inversion and crossing relations
\begin{equation}
\begin{aligned}
R(v)R(-v)&=\rho(v),\\
R_{ab}(v)^{t_a}&{}=-\sigma^y_aR_{ab}(-v-i)\sigma^y_a ,
\end{aligned}
\label{eq:cross}
\end{equation}
where $t_a$ is the transposition in the space of the spin $a$.

\head{The singlet of two auxiliary spins} Several steps below rest on one property of the $R$ matrix. Let $a$ and $b$ be two auxiliary spins with the spectral parameters $v$ and $v-i$. On their singlet state $|{\rm s}\rangle$ the two $R$ matrices of a site $j$ act as a number,
\begin{equation}
R_{aj}(v)R_{bj}(v-i)\,|{\rm s}\rangle_{ab}=-\rho(v)\,|{\rm s}\rangle_{ab} .
\label{eq:pass}
\end{equation}
Neither the singlet nor the spin $j$ is changed. This follows from the Yang--Baxter equation. With $R_{ab}(-i)=-2\Pi^{\rm s}_{ab}$, where $\Pi^{\rm s}=|{\rm s}\rangle\langle{\rm s}|$, it becomes
\begin{equation}
\Pi^{\rm s}_{ab}R_{bj}(v-i)R_{aj}(v)=R_{aj}(v)R_{bj}(v-i)\,\Pi^{\rm s}_{ab} .
\end{equation}
The projector on the left-hand side shows that the product turns the singlet into the singlet again. What remains is an operator that acts on the spin $j$ only. It conserves $\sigma^z_j$ and does not change under a spin flip. It is therefore a number, and by acting on one state one finds $-\rho(v)$.

\head{Reflection matrices} The reflection matrices of the two defects are
\begin{equation}
\begin{aligned}
\text{impurity:}\quad&K_a(v)=R_{a0}(v+i\gamma)R_{a0}(v-i\gamma),\\
\text{field:}\quad&K_a(v)=\mathrm{diag}[\phi(\zeta+v),\phi(\zeta-v)],
\end{aligned}
\label{eq:K}
\end{equation}
where $\zeta=i(1-\gamma)$. For a weak field in the gapped regime $\zeta=i(1-\gamma)+\pi/(2\eta)$. All the formulas of the Appendices hold in this case as well. Both matrices satisfy the reflection equation \cite{Cherednik1984,Sklyanin1988}
\begin{equation}
\begin{aligned}
&R_{ab}(v-w)K_a(v)R_{ab}(v+w)K_b(w)\\
&\quad=K_b(w)R_{ab}(v+w)K_a(v)R_{ab}(v-w).
\end{aligned}
\label{eq:refl}
\end{equation}
Together with the Yang--Baxter equation it guarantees that the transfer matrices~\eqref{eq:tau} commute with each other. At the special point $u=-\zeta$ the reflection matrices degenerate into projectors,
\begin{equation}
K_a(u)\propto\Pi_a ,
\label{eq:Kproj}
\end{equation}
with $\Pi_a$ from Eq.~\eqref{eq:edgemats}. For the impurity the reason is that $u-i\gamma=-i$, where $R_{a0}$ is proportional to the singlet projector. For the field the reason is that $\phi(\zeta+u)=0$.

\head{Hamiltonian} The Hamiltonian follows from the transfer matrix at $v=0$,
\begin{equation}
H=\phi(i)\,\partial_v\ln\tau(v)\big|_{v=0}+\text{const}.
\label{eq:Hlog}
\end{equation}
At this point all the matrices $R_{aj}$ are permutations, and $K_a(0)=k_0$ is a number. The derivative acts on one factor at a time. If it acts on $R_{aj}$ with $j<L$, the permutations move the result to the sites $j$ and $j+1$. This gives one half of the exchange between the two sites, once for $T_a$ and once for $\Th_a$. For $j=L$ one obtains a constant. If it acts on $K_a$, the permutations move the result to the first site. This gives $H_{\rm def}=\phi(i)K_1'(0)/k_0$ up to a constant, that is,
\begin{equation}
h=\frac{\phi(i)\,\phi'(\zeta)}{\phi(\zeta)},\quad J_d=\frac{\phi'(i\gamma)}{\rho(i\gamma)},\quad \Delta_d=\frac{\Delta}{\phi'(i\gamma)} .
\end{equation}
These are the couplings~\eqref{eq:map}.

\section{Selection of the tower and equality of its states}\label{app:flat}

\head{Eigenvalues of the transfer matrix} Consider first the state in which all the spins of the chain point up, for the impurity also the spin $0$. The trace over the auxiliary spin in Eq.~\eqref{eq:tau} is a sum of two terms. In the first one the auxiliary spin is up before and after it has crossed the chain, in the second one it is down. In both terms the number of up spins in the chain does not change, because the total $\sigma^z$ is conserved. The state is therefore only multiplied by a number, which we call $k_1$ in the first term and $k_2$ in the second one. Without any sites, $k_1$ and $k_2$ are the two diagonal elements of the reflection matrix. Every site that is added changes them into
\begin{equation}
k_1\to a(v)^2\,k_1,\qquad k_2\to b(v)^2\,k_2+k_1 .
\label{eq:recursion}
\end{equation}
If the auxiliary spin is up, it collects the factor $a(v)$ on the way to the edge and on the way back. If it is down, there are two possibilities. It can stay down both times, which gives $b(v)^2$. It can also change places with the spin of the site on the way to the edge and change back on the return. In this case it is up when it reaches the edge, which gives $k_1$. After $L$ sites the eigenvalue $k_1+k_2$ is the sum of a term $A(v)\propto a(v)^{2L}$ and a term $D(v)\propto b(v)^{2L}$. For the impurity they are
\begin{equation}
\begin{aligned}
A(v)&=[1+g(v)]\,a(v+i\gamma)a(v-i\gamma)\,a(v)^{2L},\\
D(v)&=[1-g(v)]\,b(v+i\gamma)b(v-i\gamma)\,b(v)^{2L},
\end{aligned}
\label{eq:ADimp}
\end{equation}
with $g(v)=\phi(i)/\phi(2v+i)$, and for the field
\begin{equation}
\begin{aligned}
A(v)&=[1+g(v)]\,\phi(\zeta+v)\,a(v)^{2L},\\
D(v)&=\tfrac{\phi(2v)}{\phi(2v+i)}\,\phi(\zeta-v-i)\,b(v)^{2L}.
\end{aligned}
\label{eq:ADfield}
\end{equation}
In a state $k$ with flipped spins every Bethe root multiplies the two terms by a factor of its own \cite{Sklyanin1988}, and the eigenvalue is
\begin{equation}
\Lambda_k(v)=A(v)\frac{\Q_k(v-i)}{\Q_k(v)}+D(v)\frac{\Q_k(v+i)}{\Q_k(v)}
\label{eq:TQfull}
\end{equation}
with the polynomial $\Q_k$ from Eq.~\eqref{eq:TQ}. It is zero at $v_j=\mu_j-\frac i2$. Since the transfer matrix has no poles in $v$, the poles of the two terms have to cancel at these points,
\begin{equation}
A(v_j)\Q_k(v_j-i)+D(v_j)\Q_k(v_j+i)=0 .
\label{eq:BAE}
\end{equation}
These are the Bethe equations.

\head{The boundary root} At the special point $A(u)=0$. The reason is that $K_a(u)$ is proportional to $\Pi_a$, and this projector gives zero if the auxiliary spin and all the spins of the chain point up. The ratio of the two terms in Eq.~\eqref{eq:BAE} contains the factor $[a(v_j)/b(v_j)]^{2L}$. It grows or decreases exponentially with $L$ unless $|a|=|b|$, as for a real root. In a long chain any other root must therefore lie close to a zero of one of the remaining factors. The zero of $A(v)$ at $v=u$ gives the boundary root, $\mu_b=u+\frac i2$. Let the exact position of this zero of $\Q_k$ be $v=u+\varepsilon_L$. With $A(u+\varepsilon_L)\simeq\varepsilon_LA'(u)$, where the prime denotes the derivative with respect to $v$, Eq.~\eqref{eq:BAE} gives
\begin{equation}
\varepsilon_L\simeq-\frac{D(u)}{A'(u)}\,\frac{\Q_k(u+i)}{\Q_k(u-i)} .
\label{eq:eps}
\end{equation}
The first fraction is proportional to $(w_2/w_1)^{2L}$ with $w_1=|a(u)|$ and $w_2=|b(u)|$. For the impurity and for a strong field
\begin{equation}
w_1=\frac{\phi(i\gamma)}{\phi(i)},\qquad w_2=\frac{\phi(i-i\gamma)}{\phi(i)} .
\label{eq:w12}
\end{equation}
The root exists if $w_2<w_1$. The second relation in Eq.~\eqref{eq:weights}, taken at $v=u$, shows when this is the case,
\begin{equation}
w_1^2-w_2^2=\frac{\phi(i(2\gamma-1))}{\phi(i)}=\frac{\sin[(2\gamma-1)\theta]}{\sin\theta} .
\label{eq:w12diff}
\end{equation}
For all the defects considered here $(2\gamma-1)\theta$ lies between $-\pi$ and $\pi$, so that the sine has the sign of $2\gamma-1$. For $\Delta=1$ the difference is $2\gamma-1$, and for $\Delta=\cosh\eta$ it is $\sinh[(2\gamma-1)\eta]/\sinh\eta$. For every $\Delta$ it is thus positive for $\gamma>\frac12$ and negative for $\gamma<\frac12$. For the field $w_1/w_2=|h-\Delta|$, and we obtain the conditions~\eqref{eq:threshold}.

The second fraction in Eq.~\eqref{eq:eps} contains the other roots. A real root $\mu$ contributes the factor
\begin{equation}
f(\mu)=\frac{\phi(\mu+i\gamma+\frac i2)\,\phi(\mu-i\gamma-\frac i2)}{\phi(\mu+\frac{3i}2-i\gamma)\,\phi(\mu-\frac{3i}2+i\gamma)} .
\label{eq:f}
\end{equation}
For the impurity and for a strong field it is not larger than $f(0)$, and $f(0)<(w_1/w_2)^2$. In a state with up to $L/2$ real roots the displacement is therefore smaller than a constant times $(w_2/w_1)^L$. In the ground state it decreases as $[\cot(\pi\gamma/2)]^{2L}$ for all $0\leq\Delta\leq1$ (Appendix~\ref{app:energy}).

\head{States with the occupied mode} Let us now show that the contributions of the other roots compensate each other. The argument is the same for both defects and for all $\Delta$. Consider a state that contains the boundary root. Close to $v=u$ we have $\Q_k(v)\simeq(v-u-\varepsilon_L)\,\Q_k'(u)$, so that $\Q_k(u)\simeq-\varepsilon_L\Q_k'(u)$ is exponentially small. At $v=u$ only the second term of Eq.~\eqref{eq:TQfull} is left, and with Eq.~\eqref{eq:eps} the displacement drops out,
\begin{equation}
\Lambda_k(u)=D(u)\frac{\Q_k(u+i)}{\Q_k(u)}\simeq A'(u)\frac{\Q_k(u-i)}{\Q_k'(u)} .
\label{eq:outer}
\end{equation}
At the shifted point $v=u-i$ the small number $\Q_k(u)$ appears in the numerator. The eigenvalue $\Lambda_k(u-i)$ is therefore exponentially small, but its derivative is not,
\begin{equation}
\Lambda_k'(u-i)\simeq D(u-i)\frac{\Q_k'(u)}{\Q_k(u-i)} .
\label{eq:inner}
\end{equation}
Each of the two factors depends on all the roots of the state. In the product they cancel, and we obtain Eq.~\eqref{eq:flat}. The other roots may be real or complex. We have neglected the terms proportional to $\varepsilon_L$ and the first term of Eq.~\eqref{eq:TQfull} at $v=u-i$, which contains the small factor $(h+\Delta)^{-2L}$.

\head{States with the empty mode} If the mode is empty, no zero of $\Q_k(v)$ is close to $u$. The product $\Lambda_k(u)\Lambda_k'(u-i)$, divided by $A'(u)D(u-i)$, is then
\begin{multline}
\frac{D(u)\,\Q_k(u+i)}{A'(u)\,\Q_k(u-i)}\\
\times\left[\frac{\Q_k'(u)}{\Q_k(u)}+\frac{D'(u-i)}{D(u-i)}-\frac{\Q_k'(u-i)}{\Q_k(u-i)}\right].
\label{eq:empty}
\end{multline}
The fraction in front has the same form as the displacement~\eqref{eq:eps} and is exponentially small, and the bracket grows at most linearly with $L$. A state can also contain a root close to $\mu_b$ as a part of a longer string, together with a root close to $\mu_b-i$. In this case $\Q_k(u-i)$ is small as well, the state is not amplified, and it belongs to the other tower.

\head{More than $N/2$ flipped spins} So far the roots have been counted from the state with all spins up. This is the natural choice for up to $N/2$ flipped spins. A state with more flipped spins is better described by a few up spins in the state with all spins down. For the impurity nothing changes, because $\tau(v)$ commutes with the spin flip. For the field the spin flip exchanges the two elements of $K_a(v)$. We denote the two terms of the eigenvalue by $A_\dn$ and $D_\dn$ and the polynomial of the up spins by $\bar\Q_k$. Now it is the second term that vanishes, $D_\dn(u-i)=0$, and the compensation is immediate,
\begin{equation}
\begin{aligned}
\Lambda_k(u)&\simeq A_\dn(u)\frac{\bar\Q_k(u-i)}{\bar\Q_k(u)},\\
\Lambda_k'(u-i)&\simeq D_\dn'(u-i)\frac{\bar\Q_k(u)}{\bar\Q_k(u-i)} .
\end{aligned}
\label{eq:down}
\end{equation}
No displacement of a root is needed. The product has the same value as before, because $A_\dn(u)D_\dn'(u-i)=A'(u)D(u-i)$. The exceptions are the states in which an up spin is bound to the edge. Then $\bar\Q_k$ has a zero close to $u-i$, the product is exponentially small, and the mode is empty.

\head{Projector and number of states} We conclude that
\begin{equation}
P=\lim_{L\to\infty}\frac{\tau(u)\,\tau'(u-i)}{A'(u)\,D(u-i)} .
\label{eq:Pproduct}
\end{equation}
The operator in Eq.~\eqref{eq:Pproduct} commutes with $H$ at any length, and its distance from the projector is given by the largest deviation of its eigenvalues from one and zero.

The number of states in the tower is easily found for a very strong defect. An impurity forms a singlet with the first spin, and the other $N-2$ spins are arbitrary. A strong field fixes the edge spin, and the other $N-1$ spins are arbitrary. If $\gamma$ or $\Delta$ is changed, the number of states can change only if an eigenvalue of the operator~\eqref{eq:Pproduct} goes over from one to zero. This is impossible as long as the deviations from one and zero are exponentially small. The numbers in Table~\ref{tab:defects} therefore hold as long as the mode is bound. For a weak field the same argument starts from $\Delta\to\infty$, where the edge spin is conserved by itself.

\head{The nested operator} It remains to show that Eqs.~\eqref{eq:Pproduct} and \eqref{eq:P} define the same operator. The product of two transfer matrices can be written as a single loop in which both auxiliary spins travel together. For any $w$
\begin{equation}
\begin{aligned}
&\rho(u-w)\,\rho(u+w+i)\,\tau(u)\tau(w)\\
&\quad=\tr_{ab}\bigl[\mathcal C_{ab}(w)\,T_a(u)T_b(w)\\
&\qquad\qquad\times\mathcal K_{ab}(w)\,\Th_b(w)\Th_a(u)\bigr],\\
&\mathcal K_{ab}(w)=K_a(u)R_{ab}(u+w)K_b(w)R_{ab}(w-u),\\
&\mathcal C_{ab}(w)=R_{ab}(u-w)R_{ab}(-u-w-2i).
\end{aligned}
\label{eq:tworows}
\end{equation}
To derive this, one transposes the outgoing row $T_a(u)K_a(u)$ and the returning row $\Th_a(u)$ in the space of $a$, inserts $R_{ab}(-u-w-2i)^{t_a}R_{ab}(u+w)^{t_a}=\rho(u+w+i)$ between the two, and reorders them with the Yang--Baxter equation.
The defect enters only through the matrix $\mathcal K_{ab}$ at the edge, and $\mathcal C_{ab}$ closes the loop at the far end. In $\mathcal K_{ab}(w)$ the projector $\Pi_a$ stands on the left, because $K_a(u)\propto\Pi_a$. The reflection equation~\eqref{eq:refl} allows us to write the same matrix as $R_{ab}(w-u)K_b(w)R_{ab}(u+w)K_a(u)$, with $\Pi_a$ on the right. Since $\Pi_a$ projects onto a single state, the matrix factorizes,
\begin{equation}
\mathcal K_{ab}(w)\propto\Pi_a\otimes\widetilde K_b(w) .
\label{eq:edgefactor}
\end{equation}
This holds for every $w$ and for every defect whose reflection matrix degenerates into a projector onto a single state. The second matrix $\widetilde K_b(w)$ need not be guessed: it is what remains of $\mathcal K_{ab}(w)$ in this state. For the impurity, the $R$ matrices of the spin $b$ act on the singlet of $a$ and $0$ as a number, Eq.~\eqref{eq:pass}, so that $\widetilde K_b=1$. For the field $\widetilde K_b(w)$ is the reflection matrix~\eqref{eq:K} with $\zeta$ replaced by $\zeta-i$. At $w=u-i$ this gives Eq.~\eqref{eq:edgemats}.

At $w=u-i$ both sides of Eq.~\eqref{eq:tworows} vanish, because $\rho(i)=0$ and the omitted factor in Eq.~\eqref{eq:edgefactor} vanishes as well. If the common factor is divided out, the right-hand side is the operator $X$, except for the matrix $\mathcal C_{ab}$ at the far end. After many sites only the singlet part is left, Eq.~\eqref{eq:far}, and $\mathcal C_{ab}(u-i)$ gives zero on it. This is why $\tau(u)\tau(u-i)$ is exponentially small and the derivative with respect to $w$ is needed. The derivative acts on the closing of the loop at the far end, since all the other terms still contain the vanishing factor. It yields a number that is the same for all the strings of Pauli matrices that end at a finite distance from the edge. The operators $\tau(u)\tau'(u-i)$ and $X$ thus have the same limit up to a constant factor. They differ only near the far end of the chain, where both of them have an exponentially small weight.

\head{Numerical test} We have calculated the eigenvalues of the operator~\eqref{eq:Pproduct} in all the eigenstates of chains with up to $N=12$ spins, for both defects and for $\Delta$ between $0.5$ and $\cosh2$. The number of eigenvalues larger than $1/2$ is always $2^{N-2}$ for the impurity and $2^{N-1}$ for the field. For the impurity and for a strong field with $\gamma=0.75$, the eigenvalues in a chain of $12$ spins deviate from one and zero by less than $6\times10^{-8}$, although $\Lambda_k(u)$ itself varies within the tower by a factor of $7\times10^2$ to $1.5\times10^5$. For a weak field, where the mode extends further into the chain, the deviation is larger, for instance $0.015$ for $\Delta=\cosh2$ and $h=1.06$, and it also decreases exponentially with $N$. At isolated points the constant $A'(u)D(u-i)$ vanishes, for the impurity at $\Delta=0$ and for the field at $\Delta(\Delta+h)=1$ and at $h=0$. There one has to take the limit.

\section{Localization of the charge}\label{app:column}

\head{The four maps} The maps defined by Eq.~\eqref{eq:maps} can be calculated with a trace over the spin of the site,
\begin{equation}
\E_\alpha(M)=\frac1{2\rho(u)^2}\,\tr_j\bigl[\sigma^\alpha_j\,\mathsf R_j\,M\,\mathsf R_j^{\,T}\bigr].
\label{eq:maptrace}
\end{equation}
The coefficient of the string $\sigma^{\alpha_1}_1\cdots\sigma^{\alpha_L}_L$ in $X$ is
\begin{equation}
\rho(u)^{2L}\,\tr_{ab}\bigl[\E_{\alpha_L}(\cdots\E_{\alpha_2}(\E_{\alpha_1}(M_0))\cdots)\bigr].
\label{eq:coef}
\end{equation}
For the impurity, $M_0$ acts on the spin $0$ as well. A string that contains the identity on this spin starts with $\frac14$ instead of $M_0$, and a string that contains $\sigma^\alpha_0$ starts with $-\frac14\sigma^\alpha_a$. According to the crossing relation~\eqref{eq:cross}, the map $\E_0$ is, up to a constant factor, the transfer matrix $\tr_j[R_{j1}(u)R_{j2}(u-i)R_{j3}(-u)R_{j4}(-u-i)]$ of a chain of four spins, which stand for the two indices of $M$ for $a$ and the two for $b$.

\head{How a site changes the basis matrices} Equation~\eqref{eq:pair} gives the element $\langle{\up_j}|\,\mathsf R_j|m\rangle\langle m'|\mathsf R_j^{\,T}|{\up_j}\rangle$ with respect to the spin of the site. Here we write out the terms that are indicated by dots. We denote the triplet states by $|1\rangle=|{\up\up}\rangle$, $|0\rangle$, and $|{-1}\rangle=|{\dn\dn}\rangle$, and we put $Y=h^2-\Delta^2$. With $\beta=1/b(u)$ the elements of the $R$ matrix are $a(u)=-(h-\Delta)/\beta$ and $a(-u)=-(h+\Delta)/\beta$, and we have $\rho(u)=Y/\beta^2$ and $\beta^2=Y+1$. The matrix $-\mathsf R_j/\rho(u)$, which multiplies $|m\rangle\langle m'|$ from the left, turns the states into
\begin{equation}
\begin{aligned}
|{\rm s};\up\rangle&\to|{\rm s};\up\rangle,\\
|1;\up\rangle&\to\frac1{h+\Delta}|1;\up\rangle,\\
|0;\up\rangle&\to-\frac1Y\bigl(|0;\up\rangle+\sqrt2\,\beta|1;\dn\rangle-\beta^2|{\rm s};\up\rangle\bigr),\\
|{-1};\up\rangle&\to\frac1{\Delta-h}|{-1};\up\rangle\\
&\quad\ -\frac{\sqrt2\,\beta}Y\bigl(\Delta|0;\dn\rangle+h|{\rm s};\dn\rangle\bigr),
\end{aligned}
\label{eq:table}
\end{equation}
where the arrow is the spin of the site. The other four equations follow by a flip of all the spins, which changes the sign of $|{\rm s}\rangle$. The first line is Eq.~\eqref{eq:pass}. The matrix $-\mathsf R_j^{\,T}/\rho(u)$ acts from the right on $\langle m'|$ in the same way.

\head{Eigenvalues of $\E_0$} According to Eq.~\eqref{eq:table} a site can turn a triplet state into the singlet, but not the singlet into a triplet state. If the basis matrices $|m\rangle\langle m'|$ are ordered by the number of their triplet states, the map $\E_0$ is therefore block triangular, and its eigenvalues do not change if the terms that lead from a triplet state to the singlet are left out. They are listed in Table~\ref{tab:column}. The most important block consists of the matrices $x\,(|1\rangle\langle1|+|{-1}\rangle\langle{-1}|)+y\,|0\rangle\langle0|$. A site changes the two coefficients into
\begin{equation}
\begin{pmatrix}x'\\y'\end{pmatrix}=\frac1{Y^2}\begin{pmatrix}h^2+\Delta^2&Y+1\\2\Delta^2(Y+1)&1\end{pmatrix}\begin{pmatrix}x\\y\end{pmatrix}.
\label{eq:twobytwo}
\end{equation}
The diagonal elements are the squares of the factors in Eq.~\eqref{eq:pair}, averaged over the two directions of the spin of the site. The other two elements come from the exchange of spin with the site. The eigenvalues of this $2\times2$ matrix are
\begin{equation}
r_\pm=\frac{h^2+\Delta^2+1\pm\sqrt{\mathcal R}}{2Y^2}
\label{eq:rpm}
\end{equation}
with $\mathcal R$ from Eq.~\eqref{eq:ratio}.

\begin{table}[t]
\caption{Eigenvalues of the map $\E_0$, with $Y=h^2-\Delta^2$ and with $r_z=(h^2+\Delta^2)/Y^2$ from Eq.~\eqref{eq:spin}. Last column: the basis matrices to which they belong, up to terms with fewer triplet states.}
\label{tab:column}
\begin{ruledtabular}
\begin{tabular}{lc@{\qquad}l}
Eigenvalue & Number & Basis matrices\\
\hline
$1$ & 1 & $|{\rm s}\rangle\langle{\rm s}|$\\
$-1/Y$ & 4 & $|0\rangle\langle{\rm s}|$, $|{1}\rangle\langle{-1}|$, and transposes\\
$-\Delta/Y$ & 6 & $|1\rangle\langle{\rm s}|$, $|{-1}\rangle\langle{\rm s}|$, $|1\rangle\langle0|-|0\rangle\langle{-1}|$,\\
 & & and transposes\\
$\Delta(Y+2)/Y^2$ & 2 & $|1\rangle\langle0|+|0\rangle\langle{-1}|$ and transpose\\
$r_z$ & 1 & $|1\rangle\langle1|-|{-1}\rangle\langle{-1}|$\\
$r_+,\ r_-$ & $1+1$ & $x(|1\rangle\langle1|+|{-1}\rangle\langle{-1}|)+y|0\rangle\langle0|$\\
\end{tabular}
\end{ruledtabular}
\end{table}

\head{Properties of $r_+$} We first show that $r_+$ is the largest eigenvalue after $1$. The root $\sqrt{\mathcal R}$ becomes smaller if one of the two squares in $\mathcal R$ is left out. This gives two lower bounds,
\begin{equation}
\begin{aligned}
Y^2r_+&\geq h^2+\Delta^2,\\
Y^2r_+&\geq\tfrac12(h^2+\Delta^2+1)+\sqrt2\,\Delta\,|Y+1| .
\end{aligned}
\label{eq:bounds}
\end{equation}
Because of $|Y|=|h^2-\Delta^2|\leq h^2+\Delta^2$ the first bound gives $r_+\geq r_z$ and $r_+\geq1/|Y|$. Because of $h^2+\Delta^2+1\geq2\Delta$ the right-hand side of the second one is not smaller than $\Delta(1+|Y+1|)$, and therefore not smaller than $\Delta|Y|$ and $\Delta|Y+2|$. This covers the two remaining eigenvalues in Table~\ref{tab:column}. The sum $r_++r_-$ is positive, so that $|r_-|\leq r_+$ as well.

Now we show that $r_+<1$ exactly if the mode is bound. For $r=1$ the characteristic equation of the matrix~\eqref{eq:twobytwo} reads
\begin{equation}
Y(Y+1)\left[(Y-1)^2-4\Delta^2\right]=0 .
\label{eq:rone}
\end{equation}
At $Y=0$ the eigenvalue $r_+$ is infinite. The other solutions are $h=\Delta+1$, $h=|\Delta-1|$, and $h^2=\Delta^2-1$. At $h=1-\Delta$ for $\Delta<1$ and at $h^2=\Delta^2-1$ it is the smaller eigenvalue $r_-$ that is equal to one. Thus $r_+$ is equal to one only at the critical fields $h_{c,2}$ and $h_{c,1}$. For $h>h_{c,2}$ it is smaller than one, because it vanishes for $h\to\infty$. For $h<h_{c,1}$ it is smaller than one as well, see Eq.~\eqref{eq:szm} for $h=0$. For all the other fields it is larger than one, because it diverges at $h=\Delta$. Close to the threshold and for $\Delta>0$
\begin{equation}
1-r_+\simeq\frac{8(\Delta+1)}{3(2\Delta+1)}\,(h-h_{c,2}),
\label{eq:near}
\end{equation}
so that $\ell$ diverges as the inverse of the distance. For $\Delta=0$, where $r_+=1/h^2$, the right-hand side is $2(h-1)$. For $h_{c,1}$ one replaces $\Delta$ by $-\Delta$ and $h$ by $-h$.

\head{The far end and the constant $c_L$} All the sites after the last Pauli matrix of a string have the identity, and each of them applies the map $\E_0$. If the mode is bound, all the eigenvalues in Table~\ref{tab:column} except the first one are smaller than one in absolute value, so that only the singlet part is left after many sites,
\begin{equation}
\E_0^{\,n}(M)\to\Pi^{\rm s}\,\tr_{ab}(\Omega M),\qquad n\to\infty .
\label{eq:far}
\end{equation}
The rest of the chain thus contributes nothing but the number $\tr_{ab}(\Omega M)$, which says how much of $M$ survives. The number does not change if one more of these sites is included, $\tr_{ab}[\Omega\,\E_0(M)]=\tr_{ab}(\Omega M)$ for every $M$. In other words, the $4\times4$ matrix $\Omega$ is the left eigenvector of $\E_0$ with the eigenvalue one. With Eq.~\eqref{eq:table} this condition gives
\begin{equation}
\begin{gathered}
\Omega=\omega_1\bigl(|1\rangle\langle1|+|{-1}\rangle\langle{-1}|\bigr)+\omega_0|0\rangle\langle0|+|{\rm s}\rangle\langle{\rm s}|,\\
\omega_1=\frac{(Y+1)(h^2+\Delta^2-1)}{\mathcal N},\qquad \omega_0=\frac{(Y+1)^2}{\mathcal N},\\
\mathcal N=\left[(h+\Delta)^2-1\right]\left[(h-\Delta)^2-1\right].
\end{gathered}
\label{eq:Omega}
\end{equation}
This also fixes the constant $c_L$ in Eq.~\eqref{eq:P}. The coefficient of the identity in $P$ is $2^{-N}\,\Tr P$, that is, $\frac12$ for the field and $\frac14$ for the impurity. In $X$ it is $\rho(u)^{2L}x_0$ with $x_0=\tr_{ab}(\Omega M_0)$ for the field and $x_0=\frac14\tr_{ab}\Omega$ for the impurity. Hence
\begin{equation}
\begin{aligned}
\text{impurity:}\quad&c_L=4x_0\,\rho(u)^{2L}={}\frac{4\,\phi'(u)^2\rho(u)^{2L+1}}{\rho(2u)},\\
\text{field:}\quad&c_L=2x_0\,\rho(u)^{2L}={}2\rho(u)^{2L}(Y+1)\\
&\qquad\times\frac{(\Delta+h)(\Delta^2+\Delta h-1)}{(h+\Delta)^2-1}.
\end{aligned}
\label{eq:cL}
\end{equation}

\head{The weights $W_j$} According to Eqs.~\eqref{eq:charges}, \eqref{eq:P}, and \eqref{eq:far}, the coefficient of the string $\sigma^{\alpha_1}_1\cdots\sigma^{\alpha_j}_j$ in $Q$ is $\tr_{ab}[\Omega\,\E_{\alpha_j}(\cdots\E_{\alpha_1}(M_0)\cdots)]/x_0$. The square of this expression is a product of two traces, one for each copy of $M_0$. The sum over the $3\cdot4^{j-1}$ strings that end at site $j$ is
\begin{equation}
W_j\propto\underbrace{\bigl\langle\Omega\otimes\Omega\bigr|}_{\text{after }j}\ \underbrace{\sum_{\alpha\neq0}\E_\alpha\otimes\E_\alpha}_{\text{site }j}\ \underbrace{\mathbb D^{\,j-1}}_{\text{before }j}\ \underbrace{\bigl|M_0\otimes M_0\bigr\rangle}_{\text{edge}}
\label{eq:Wexact}
\end{equation}
with $\langle\Omega\otimes\Omega|M\otimes M'\rangle=\tr_{ab}(\Omega M)\,\tr_{ab}(\Omega M')$. This formula is read from right to left. The sites before $j$ can have the identity or any Pauli matrix, and each of them applies the map $\mathbb D$, Eq.~\eqref{eq:D}. The site $j$ has the last Pauli matrix of the string, so that the identity is left out of the sum. The sites after $j$ have the identity and are contained in $\Omega$. The constant of proportionality is $1/[(Q|Q)\,x_0^2]$, where $(Q|Q)=1$ for the field and $(Q|Q)=3$ for the impurity. For the impurity, $M_0\otimes M_0$ stands for the sum over the four Pauli matrices of the spin $0$.

We expand both copies in the basis matrices $|m\rangle\langle m'|$. If one of the copies is $\Pi^{\rm s}$, only the term with the identity is left in Eq.~\eqref{eq:D}, and the string has ended. Each copy must therefore contain at least one triplet state. The slowest decay comes from the products with exactly one triplet state in each copy, on the right in one copy and on the left in the other one,
\begin{equation}
\begin{aligned}
\Phi_1&=|{\rm s}\rangle\langle1|\otimes|1\rangle\langle{\rm s}|+|{\rm s}\rangle\langle{-1}|\otimes|{-1}\rangle\langle{\rm s}|,\\
\Phi_0&=|{\rm s}\rangle\langle0|\otimes|0\rangle\langle{\rm s}| ,
\end{aligned}
\label{eq:Phi}
\end{equation}
and the same products with left and right interchanged. From Eq.~\eqref{eq:table} we find
\begin{equation}
\begin{aligned}
\mathbb D(\Phi_1)&=\frac1{Y^2}\bigl[(h^2+\Delta^2)\,\Phi_1+2\Delta^2(Y+1)\,\Phi_0\\
&\qquad\quad+2h^2(Y+1)\,\Pi^{\rm s}\otimes\Pi^{\rm s}\bigr],\\
\mathbb D(\Phi_0)&=\frac1{Y^2}\bigl[(Y+1)\,\Phi_1+\Phi_0\\
&\qquad\quad+(Y+1)^2\,\Pi^{\rm s}\otimes\Pi^{\rm s}\bigr].
\end{aligned}
\label{eq:DPhi}
\end{equation}
For the combination $x\,\Phi_1+y\,\Phi_0$ this is again Eq.~\eqref{eq:twobytwo}. The last terms in Eq.~\eqref{eq:DPhi} describe the strings that end at this site. Far from the edge they decrease by the factor $r_+$ per site as well, which gives Eq.~\eqref{eq:Wj}. For $\Delta=1$ and $h=4$ these products account for $99.4\%$ of $W_2$ and for $99.98\%$ of $W_5$.

The other products of basis matrices decrease faster, or at least not more slowly. The map $\mathbb D$ is block triangular, too, and its eigenvalues can be found separately for every choice of the states that are triplet states. A single triplet state gives the eigenvalues $-1/Y$ and $-\Delta/Y$. For two triplet states the eigenvalues are those of Table~\ref{tab:column} or, by the Cauchy--Schwarz inequality, not larger in modulus than $r_+$. For three and four triplet states we have no analytic bound. We have diagonalized the corresponding matrices of the dimensions $27$ and $81$ numerically at $288$ points, which cover both regions in which the mode is bound. Their eigenvalues are always smaller than $r_+$.

At the free-fermion point the weights can be calculated directly from the orbital~\eqref{eq:orbital}. For the field
\begin{equation}
W_j=\psi_b(j)^2\left[2-(1+h^{-2})\,h^{-2(j-1)}\right]
\label{eq:Wff}
\end{equation}
with $\psi_b(j)^2=(1-h^{-2})h^{-2(j-1)}$. The first term is proportional to $r_+^{\,j}$ and comes from the products with one triplet state in each copy. The second term is proportional to $r_+^{\,2j}$ and comes from the products with four triplet states.

\head{Complex field} For a complex field, $W_j$ contains the squares of the absolute values of the coefficients, and the second copy has to be replaced by its complex conjugate. The same calculation then gives
\begin{equation}
r_+=\frac{a+1+\sqrt{(a-1)^2+8\Delta^2\,|h^2-\Delta^2+1|^2}}{2\,|h^2-\Delta^2|^2}
\label{eq:complexh}
\end{equation}
with $a=|h|^2+\Delta^2$. For a real field this is Eq.~\eqref{eq:ratio}. The factor is smaller than one if and only if $|h-\Delta|>1$ and $|h+\Delta|>1$, and for $\mathrm{Re}\,h\geq0$ the second condition follows from the first. For $h=\pm i\kappa$ it is equal to one at $\kappa^2+\Delta^2=1$. In the isotropic chain Eq.~\eqref{eq:complexh} simplifies to $r_+=(2|h|^2+1)/|h^2-1|^2$, that is,
\begin{equation}
1-r_+=\frac{|h|^4}{|h^2-1|^2}\left[1-4\left(\mathrm{Re}\,\frac1h\right)^{\!2}\right].
\label{eq:complexiso}
\end{equation}
The charge is then localized exactly for $|\mathrm{Re}(1/h)|<1/2$, and its localization length $\ell\simeq1/(1-r_+)$ grows as $|h|^{-4}$ for small $|h|$.

The operator $P$ is not Hermitian for a complex field, but it is still a projector that commutes with $H$. We have checked this for imaginary fields in chains of up to $60$ spins. If $\kappa^2+\Delta^2>1$, the norms of $P^2-P$ and of $[H,P]$, relative to that of $P$, decrease exponentially with the length of the chain, the latter by a factor of $\sqrt{r_+}$ per site. If $\kappa^2+\Delta^2<1$, they do not decrease. We have also checked the isotropic chain of Ref.~\cite{KattelPT2023}, in which the fields $h$ and $h^*$ act on the two ends, for up to $120$ spins and $\mathrm{Im}(1/h)$ up to $2$. If $|\mathrm{Re}(1/h)|<1/2$, each end has a charge of its own, and the spectrum splits into four towers with a quarter of the states each.

\section{Overlaps and the limit of zero field}\label{app:overlap}

\head{The spins of the chain} For the field the overlap with the spin at site $j$ is
\begin{equation}
(\sigma^z_j|Q)=\frac1{x_0}\,\tr_{ab}\bigl[\Omega\,\E_z\bigl(\E_0^{\,j-1}(M_0)\bigr)\bigr] .
\label{eq:overlap}
\end{equation}
The sites before $j$ have no Pauli matrix, and each of them applies the map $\E_0$. The site $j$ applies $\E_z$, and the sites after $j$ are replaced by $\Omega$. Only a part of $M_0$ contributes to this number. To see this, we turn over the two auxiliary spins, that is, we replace $M_0$ by $SM_0S$ with $S=\sigma^x_a\sigma^x_b$. The $R$ matrices do not change if all the spins are turned over, and the spin of the site is traced over in Eq.~\eqref{eq:maptrace}. Therefore $\E_0(SMS)=S\,\E_0(M)\,S$. In $\E_z$ the matrix $\sigma^z_j$ changes its sign, and $\E_z(SMS)=-S\,\E_z(M)\,S$. Since $S\Omega S=\Omega$, the number in Eq.~\eqref{eq:overlap} changes its sign if $M_0$ is replaced by $SM_0S$. The even part $\frac12(M_0+SM_0S)$ does not change under this replacement. Its contribution is equal to minus itself, that is, zero. Only the odd part $\frac12(M_0-SM_0S)$ contributes. With Eq.~\eqref{eq:edgemats} it is
\begin{equation}
\tfrac h2\bigl(|1\rangle\langle1|-|{-1}\rangle\langle{-1}|\bigr)-\tfrac\Delta2(Y+1)\bigl(|0\rangle\langle{\rm s}|+|{\rm s}\rangle\langle0|\bigr),
\label{eq:oddpart}
\end{equation}
and Eq.~\eqref{eq:table} shows that this is an eigenvector of $\E_0$ with the eigenvalue $r_z$ of Table~\ref{tab:column}. Every site thus multiplies the overlap by $r_z$, and $(\sigma^z_j|Q)=(\sigma^z_1|Q)\,r_z^{\,j-1}$.

The sum of the overlaps follows from the average of $\sum_j\sigma^z_j$ over the states of the tower. For a very strong field, or for a weak field and $\Delta\to\infty$, the edge spin points down in all these states. The other $N-1$ spins take all their configurations. They point up as often as down and cancel in the average, which is therefore $-1$. For other fields the eigenstates are more complicated, but each of them still has a definite value of $\sum_j\sigma^z_j$, because this operator commutes with $H$. The number of states of the tower with a given value is an integer. It cannot change as long as the mode is bound, and the average remains $-1$. In the other tower the average is $+1$. This gives $\sum_j(\sigma^z_j|Q)=-1$, and Eq.~\eqref{eq:spin} follows.

\head{The bond} For the impurity the coefficients of $\sigma^z_0\sigma^z_1$ and of $\sigma^x_0\sigma^x_1$ in $P$ are
\begin{equation}
p_\alpha=-\frac{\tr_{ab}\left[\Omega\,\E_\alpha(\sigma^\alpha_a)\right]}{4\,\tr_{ab}\Omega},\qquad\alpha=z,x,
\label{eq:palpha}
\end{equation}
because the string starts with $-\frac14\sigma^\alpha_a$. The traces are evaluated with Eqs.~\eqref{eq:table} and \eqref{eq:Omega}. In terms of $w_1$ and $w_2$ from Eq.~\eqref{eq:w12} and of $\rho=1-w_2^2$, for which $h-\Delta=w_1/w_2$ and $h+\Delta=\rho/(w_1w_2)$, the result is
\begin{equation}
\begin{aligned}
p_z&=\frac{(w_1^2-w_2^2)\,(3w_1^2w_2^2-w_1^2-\rho^2)}{4w_1^2(w_1^2+\rho)\rho^2},\\
p_x&=\frac{(w_1^2-w_2^2)\,[w_1^2w_2^2-\rho(1+\rho)]}{4w_1(w_1^2+\rho)\rho^2} .
\end{aligned}
\end{equation}
The contribution of the charge to the memory of the bond is
\begin{equation}
\frac{(B|Q)^2}{(Q|Q)}=\frac{16}{9}\left(p_z+2p_x\right)^2 .
\label{eq:bondgen}
\end{equation}
In the isotropic chain $w_1=\gamma$, $w_2=1-\gamma$, and $p_z=p_x$, which gives Eq.~\eqref{eq:bond}. For $\sigma^z_0\sigma^z_1$ and $(\sigma^x_0\sigma^x_1+\sigma^y_0\sigma^y_1)/\sqrt2$ taken separately the contribution is $16p_z^2/3$ and $32p_x^2/3$.

\head{Free fermions} At the free-fermion point the exact memory is known. In a long chain the orbitals of the band contribute only terms of the order of $1/L$ to the infinite-time average, so that only the localized orbitals matter. For the field the memory of the edge spin is $\psi_b(1)^4=(1-h^{-2})^2$ and is exhausted by $Q$. The impurity binds two orbitals with the energies $\mp4/\sin\pi\gamma$, one below and one above the band. They decay as $[\mp\cot(\pi\gamma/2)]^j$, and their weights on the spins $0$ and $1$ are
\begin{equation}
\psi(1)^2=\frac{\psi(0)^2}{\sin^2(\pi\gamma/2)}=-\frac{\cos\pi\gamma}{2\sin^4(\pi\gamma/2)} .
\label{eq:twoorbitals}
\end{equation}
For a strong impurity the singlet of the spins $0$ and $1$ is the state in which the lower orbital is occupied and the upper one is empty, so that $P=n_-(1-n_+)$. This remains true for all $\gamma>\frac12$. With $\tilde n_\pm=2n_\pm-1$ the charge is
\begin{equation}
Q=\tilde n_--\tilde n_+-\tilde n_-\tilde n_+,
\end{equation}
while each of the three terms is conserved separately. Let $y=4\psi(0)^2\psi(1)^2=\cos^2(\pi\gamma)/\sin^6(\pi\gamma/2)$. The transverse part $(\sigma^x_0\sigma^x_1+\sigma^y_0\sigma^y_1)/\sqrt2$ of the bond has the overlap $\sqrt{y/2}$ in absolute value with $\tilde n_-$ and with $\tilde n_+$, and the longitudinal part $\sigma^z_0\sigma^z_1$ has the overlap $y$ with $\tilde n_-\tilde n_+$. The memory of the bond is therefore $D_B=(2y+y^2)/3$, of which $Q$ accounts for $(2\sqrt y+y)^2/9$.

\head{Zero field} Let $P(h)$ be the projector for a weak field $h$ and $F$ the spin flip. Since $FH(-h)F=H(h)$, the operator $FP(-h)F$ is a second conserved projector of the same Hamiltonian $H(h)$. It selects the states in which an up spin is bound to the edge in a background of down spins. The two projectors commute, because both are functions of the same transfer matrices. Their product is therefore a projector, too, and its trace is an integer. For $\Delta\to\infty$ they are $\frac12(1\mp\sigma^z_1)$, and the product is zero. The integer cannot change as long as the mode stays bound, so that the product is zero for all $h<h_{c,1}$. Each of the two projectors has the rank $2^{N-1}$. Hence
\begin{equation}
P(h)+F\,P(-h)\,F=1
\label{eq:flipgen}
\end{equation}
in a long chain. At $h=0$ this is Eq.~\eqref{eq:flip}. The limit $L\to\infty$ has to be taken first, because at $h=0$ the levels of a finite chain form pairs with exponentially small splittings.

The strong zero mode of Ref.~\cite{Fendley2016} is known in closed form \cite{EsslerFendleyVernier}. Normalized to $\Psi^2=1$ it is
\begin{equation}
\begin{aligned}
\Psi&=\left(1-\Delta^{-2}\right)\sum_j\Delta^{-2(j-1)}\sigma^z_j\sum_{\rm pairs}\prod_{(k,l)}\psi_{kl},\\
\psi_{kl}&=\Delta^{l-k}(1-\Delta^2)\left(\sigma^x_k\sigma^x_l+\sigma^y_k\sigma^y_l\right),
\end{aligned}
\label{eq:fendley}
\end{equation}
where the pairs $k<l$ are placed one after another on the sites before $j$. All the strings in this sum are different, and the weight $W_j$ can be calculated site by site with a $2\times2$ matrix, whose two states are ``between two pairs'' and ``inside a pair''. The larger eigenvalue of this matrix gives Eq.~\eqref{eq:szm}. We have also compared the coefficients of the strings directly. For all the $1023$ strings on the first five sites of an infinitely long chain, and for $\Delta=1.5$, $2$, and $3$, they agree with Eq.~\eqref{eq:coef} at $h=0$ within the rounding error, with $Q=-\Psi$.

\head{Strong zero mode of the impurity chain} At $v=\pi/(2\eta)$ one has $b(v+i\gamma)=b(v-i\gamma)$ and $a(v+i\gamma)\,a(v-i\gamma)=b(v+i\gamma)\,b(v-i\gamma)-1$, and the same with $\gamma=0$. This gives
\begin{equation}
\begin{aligned}
R_{aj}(v)\,\sigma^z_a\,R_{aj}(v)&\propto\sigma^z_a,\\
R_{a0}(v+i\gamma)\,\sigma^z_a\,R_{a0}(v-i\gamma)&\propto\sigma^z_a .
\end{aligned}
\end{equation}
The way back along the chain is therefore the inverse of the way out, up to a factor $\sigma^z_a$ on each side. With $M_a=T_a(v)R_{a0}(v+i\gamma)$, Eq.~\eqref{eq:Psi} becomes
\begin{equation}
\Psi=\lim_{L\to\infty}\tfrac12\,\tr_a\!\left[M_a\,\sigma^z_a\,M_a^{-1}\right].
\end{equation}
The trace can be evaluated site by site. Let $\Psi_j$ be Fendley's operator~\eqref{eq:fendley} of the chain that begins at site $j$, $\bar c^{\,2}=\cosh^2\!\gamma\eta/(\cosh^2\!\gamma\eta+\sinh^2\!\eta)$, and $\bar s^{\,2}=1-\bar c^{\,2}$. Then
\begin{equation}
\begin{aligned}
\Psi={}&\bar s^{\,2}\sigma^z_0+\bar c^{\,2}\,\Psi_1\\
&-\bar s\,\bar c\sum_{l\geq1}\frac{\sinh\eta}{\Delta^{l}}\left(\sigma^x_0\sigma^x_l+\sigma^y_0\sigma^y_l\right)\Psi_{l+1} .
\end{aligned}
\label{eq:Psiclosed}
\end{equation}
The impurity changes only the coefficients of the first step. For every $\gamma$, $\Psi$ thus decays with the same factor~\eqref{eq:szm} as Fendley's operator, and for $\gamma=0$ it is this operator for the chain that begins at site $0$. We checked numerically that $[P,\Psi]$ decreases exponentially with $L$.

\head{The component $B_{\rm an}$ of the bond} Table~\ref{tab:Ban} shows the memory of $B_{\rm an}=(2\sigma^z_0\sigma^z_1-\sigma^x_0\sigma^x_1-\sigma^y_0\sigma^y_1)/\sqrt6$, which is orthogonal to the bond $B$. The contribution of $Q$ to it is $\frac{32}{9}(p_z-p_x)^2$ and does not exceed $0.005$ for the couplings of the table. The memory was calculated by evolving $B_{\rm an}$ as a matrix-product operator in a chain of $N=100$ spins, in the same way as the curves of Fig.~\ref{fig:memory}. The cutoff is $10^{-10}$, the time step $\delta t$ lies between $0.0625$ and $0.125$, and the maximum bond dimension is $\chi=128$, or $\chi=256$ for the impurity with $\Delta=0.5$ and $\cosh1$. For $\Delta\leq1$ the memory decays and is smaller than $0.003$ at the end, as expected if it vanishes at long times. For $\Delta>1$ it stays finite, because the charge $Q_{1,1}Q_{2,2}$ of
Appendix~\ref{app:higher} overlaps with $B_{\rm an}$. For $\Delta=\cosh2$ with the impurity the signal still oscillates between $0.50$ and $0.61$ at $t\geq12$, and only its average is given. The bond dimension matters most for $\Delta=\cosh1$, where with the impurity $\chi=128$ gives a value that is lower by $0.003$ in the second window and by $0.01$ in the last one.

\begin{table}[t]
\caption{Memory of $B_{\rm an}$ on the first bond of a chain with $N=100$ spins, averaged over three time windows.}
\label{tab:Ban}
\begin{ruledtabular}
\begin{tabular}{lccc}
$\Delta$ & $4\leq t\leq6$ & $8\leq t\leq10$ & $12\leq t\leq16$\\
\hline
\multicolumn{4}{l}{Impurity, $\gamma=0.7$}\\
$0.5$ & $0.014$ & $0.0046$ & $0.0023$\\
$1$ & $0.014$ & $0.0053$ & $0.0025$\\
$\cosh1$ & $0.228$ & $0.226$ & $0.223$\\
$\cosh2$ & $0.623$ & $0.563$ & $0.555$\\
\hline
\multicolumn{4}{l}{No impurity}\\
$0.5$ & $0.0020$ & $0.0007$ & $0.0007$\\
$1$ & $0.010$ & $0.0035$ & $0.0016$\\
$\cosh1$ & $0.206$ & $0.201$ & $0.195$\\
$\cosh2$ & $0.392$ & $0.353$ & $0.343$\\
\end{tabular}
\end{ruledtabular}
\end{table}

\section{Energy of the mode and position of the boundary root}\label{app:energy}

\head{Energy of a root} By Eq.~\eqref{eq:Hlog} the energy of a state follows from $\Lambda_k(v)$ close to $v=0$, where the second term of Eq.~\eqref{eq:TQfull} is proportional to $v^{2L}$ and does not contribute. Every root adds
\begin{equation}
e(\mu)=\frac{2\,\phi(i)^2}{\phi(\mu+\frac i2)\,\phi(\mu-\frac i2)}
\label{eq:eroot}
\end{equation}
to the energy of the state with all spins up. In the isotropic chain this is $e(\mu)=-2/(\mu^2+\frac14)$. For the boundary root it is $e(\mu_b)=-2/(w_1w_2)$. This is the energy of the bound flipped spin of Sec.~\ref{sec:defects}, whose wave function changes by the factor $-w_2/w_1$ from site to site for both defects.

\head{Energy of the mode} In the ground state the bulk is filled with real roots. The boundary root shifts them, and the energy of this shift has to be added to $e(\mu_b)$. Let $0\leq\Delta\leq1$. We define
\begin{equation}
\begin{aligned}
q_n(\mu)&=\frac\theta\pi\,\frac{\sin n\theta}{\cosh2\theta\mu-\cos n\theta},\\
\tilde q_n(\omega)&=\int\!d\mu\,e^{i\omega\mu}q_n(\mu)=\frac{\sinh[(p-n)\omega/2]}{\sinh\frac{\sinh[(\pi/\theta-n)\omega/2]}{\sinh[\pi\omega/(2\theta)]}} .
\end{aligned}
\label{eq:qn}
\end{equation}
In the isotropic chain $\tilde q_n=e^{-n|\omega|/2}$. The energy of a real root is $e(\mu)=-4\pi\frac{\sin\theta}\theta\,q_1(\mu)$. According to the logarithm of the Bethe equations, the boundary root changes the density of the real roots and of their mirror images $-\mu$ by $\delta\sigma(\mu)$ with
\begin{equation}
\delta\sigma+q_2*\delta\sigma=-q_{3-2\gamma}-q_{1+2\gamma},
\label{eq:shift}
\end{equation}
where the star denotes the convolution. The total change of the energy is
\begin{equation}
\begin{aligned}
&e(\mu_b)+\frac12\int\!d\mu\,e(\mu)\,\delta\sigma(\mu)\\
&\quad=-\frac{2\sin\theta}\theta\int_{-\infty}^\infty\!d\omega\,\frac{\cosh[(\gamma-\frac12)\omega]}{2\cosh(\omega/2)}\\
&\quad=-\frac{\sin\theta}\theta\,\frac{2\pi}{\sin\pi\gamma} .
\end{aligned}
\label{eq:Ebint}
\end{equation}
The mode lowers the energy by this amount, and Eq.~\eqref{eq:Eb} is the energy needed to empty it. The impurity and the field give the same result, because the terms of the Bethe equations that depend on the defect do not enter Eq.~\eqref{eq:shift}. A spinon is a hole in the distribution of the real roots. The same calculation gives its energy
\begin{equation}
E_{\rm sp}(\mu)=\frac{\sin\theta}\theta\,\frac{2\pi}{\cosh\pi\mu} ,
\label{eq:spinon}
\end{equation}
so that $E_b$ is the energy of a spinon continued to $\mu=\mu_b$. The bound states of the sine-Gordon model with a boundary have the same property: their energy is that of a soliton at an imaginary rapidity \cite{Skorik1995}. For $\Delta=0$ it is $4/\sin\pi\gamma$, the binding energy of the lower orbital in Appendix~\ref{app:overlap}.

\head{Additional conserved charge} The next charge after $H$ that is contained in $\ln\tau(v)$ is $I_4$. We consider the Hamiltonian
\begin{equation}
H_\lambda=H+\lambda I_4,\qquad I_4=\phi(i)\,\partial_v^3\ln\tau(v)\big|_{v=0} .
\label{eq:Hlambda}
\end{equation}
A root enters $\ln\Lambda_k(v)$ only through $v-\mu$ and $v+\mu$, so that two derivatives with respect to $v$ can be replaced by two derivatives with respect to $\mu$. If a root contributes $e(\mu)$ to the eigenvalue of $H$, it contributes $e''(\mu)$ to the eigenvalue of $I_4$. The calculation above is linear in $e(\mu)$, and the density of the roots does not change as long as the ground state of the bulk does not change. Hence $E_b(\lambda)=(1+\lambda\,\partial_\mu^2)E_{\rm sp}(\mu)$ at $\mu=\mu_b$, that is,
\begin{equation}
E_b(\lambda)=E_b\left(1-\frac{\lambda}{\lambda_0}\right),\qquad
\lambda_0=\frac{\sin^2\pi\gamma}{\pi^2(1+\cos^2\pi\gamma)}
\label{eq:Eblambda}
\end{equation}
for all $0\leq\Delta\leq1$. The ground state of the bulk stays the same as long as $(1+\lambda\,\partial_\mu^2)E_{\rm sp}(\mu)$ is positive for all real $\mu$, that is, for $|\lambda|<1/\pi^2$. Since $\lambda_0<1/\pi^2$, the energy of the mode vanishes before the bulk changes. We have checked Eq.~\eqref{eq:Eblambda} numerically. For $\Delta=0.2$, $0.5$, $0.8$, and $1$, for both defects, and for $\lambda$ up to $1.5\,\lambda_0$, we have solved the Bethe equations for chains of up to $160$ sites. Extrapolated to $L\to\infty$, the energies agree with the formula within $1.5\times10^{-3}$ for $\Delta=1$ and within $10^{-4}$ for $\Delta<1$.

\head{Position of the boundary root in the ground state} The real roots $\mu>0$ of the ground state have the density $1/\cosh\pi\mu$ per site. With the factors~\eqref{eq:f} the displacement~\eqref{eq:eps} becomes $|\varepsilon_L|\propto e^{-2\nu L}$ with
\begin{equation}
\nu=\ln\frac{w_1}{w_2}-\frac12\int_{-\infty}^\infty\!d\mu\,\frac{\ln f(\mu)}{2\cosh\pi\mu} .
\label{eq:nu}
\end{equation}
The derivative of $\nu$ with respect to $\gamma$ is the integral over $\omega$ in Eq.~\eqref{eq:Ebint}, so that $d\nu/d\gamma=\pi/\sin\pi\gamma$. Since $\nu=0$ at $\gamma=\frac12$, we obtain $\nu=\ln\tan(\pi\gamma/2)$. The displacement thus decreases as $[\cot(\pi\gamma/2)]^{2L}$, for both defects and for all $0\leq\Delta\leq1$. This is slower than the factor $(w_2/w_1)^{2L}$ for a single flipped spin.

\head{Several flipped spins} In the state with all the other spins up, a string of $n$ flipped spins is bound to the edge for $h>h_n=\sin\theta\cot(n\theta/2)$, that is, for $h>2/n$ in the isotropic chain. It consists of the $n$ roots $\mu_b,\mu_b+i,\dots,\mu_b+(n-1)i$. In the sum of their energies~\eqref{eq:eroot} all the terms cancel except the first and the last one, which gives
\begin{equation}
E_n=-\frac{2(h^2+\sin^2\theta)}{h-\sin\theta\cot n\theta} .
\label{eq:En}
\end{equation}
If the whole string moves by one site, its amplitude is multiplied by the factor $\sin[\theta(1-\gamma)]/\sin[\theta(n-1+\gamma)]$ in absolute value. This is smaller than one for $1-\gamma<n/2$, that is, for $h>h_n$. For $n=1$ this is the threshold~\eqref{eq:threshold}. For $\Delta=\cos(\pi/m)$ with an integer $m$ the longest string has $n=m-1$ and is bound for $h>1-\Delta$, which is the field at which the memory disappears. The wave function of the string is $\prod_{j=1}^nz_j^{x_j}$ for flipped spins at the sites $x_1<\dots<x_n$, with $z_1=1/(\Delta-h)$ and $z_{j+1}=1/(2\Delta-z_j)$. For $\Delta=0.5$, $0.8$, $1$, and $\cosh1$ and all $n\leq3$ that are allowed, we have checked in a chain of $100$ sites that it solves the Schr\"odinger equation with the energy~\eqref{eq:En}. At $h=1.3\,h_n$ the error is smaller than $10^{-6}$, and below $h_n$ the string is no longer bound to the edge.

\section{Numerical methods and further data}\label{app:num}

Table~\ref{tab:long} shows how well $X/c_L$ satisfies the two properties of a conserved projector in a finite chain. Both norms are obtained from the matrix-product form of $X$ without further approximations. The norm of the commutator decreases by a factor of $\sqrt{r_+}$ per site.

In short chains all the eigenstates are available, and $X/c_L$ can be compared with the exact projector onto the tower. For $\Delta=1$ and $\gamma=0.75$ the expectation values $\langle k|X|k\rangle/c_L$ in a chain of $10$ spins deviate from one or zero by at most $6.6\times10^{-8}$ for the impurity and $1.1\times10^{-8}$ for the field.

\begin{table*}[t]
\caption{Violation of $P^2=P$ and of $[H,P]=0$ by $P=X/c_L$ in a chain with $L$ bulk sites, relative to the norm of $P$. $X$ is normalized here by its trace. The last two columns compare the factor by which the commutator decreases per site between $L=100$ and $L=200$ with $\sqrt{r_+}$. The commutator is reduced to a term on the last site of the chain, so that it can be followed far below the rounding error.}
\label{tab:long}
\begin{ruledtabular}
\begin{tabular}{|llcccc|ccccc|}
 & & & \multicolumn{3}{c}{$\|P^2-P\|/\|P\|$} & \multicolumn{3}{c}{$\|[H,P]\|/\|P\|$} & & \\
 \hline
Defect & $\Delta$ & $\gamma$ or $h$ & $L=50$ & $100$ & $200$ & $L=50$ & $100$ & $200$ & Factor per site & $\sqrt{r_+}$\\
\hline
Field & $0.5$ & $h=2.5$ & $<10^{-12}$ & $<10^{-12}$ & $<10^{-12}$ & $4.3\times10^{-15}$ & $1.2\times10^{-29}$ & $8.7\times10^{-59}$ & $0.5113$ & $0.5113$\\
Field & $1$ & $h=3$ & $<10^{-12}$ & $<10^{-12}$ & $<10^{-12}$ & $1.1\times10^{-13}$ & $6.9\times10^{-27}$ & $3.0\times10^{-53}$ & $0.5449$ & $0.5449$\\
Field & $\cosh1$ & $h=3.5$ & $<10^{-12}$ & $<10^{-12}$ & $<10^{-12}$ & $2.2\times10^{-12}$ & $2.7\times10^{-24}$ & $3.9\times10^{-48}$ & $0.5776$ & $0.5776$\\
Field, weak & $\cosh2$ & $h=1.5$ & $<10^{-12}$ & $<10^{-12}$ & $<10^{-12}$ & $2.4\times10^{-8}$ & $1.9\times10^{-16}$ & $1.3\times10^{-32}$ & $0.6888$ & $0.6888$\\
Field, weak & $\cosh2$ & $h=0$ & $<10^{-12}$ & $<10^{-12}$ & $<10^{-12}$ & $1.8\times10^{-10}$ & $1.0\times10^{-20}$ & $3.0\times10^{-41}$ & $0.6235$ & $0.6235$\\
Field, weak & $\cosh1$ & $h=0.2$ & $1.1\times10^{-3}$ & $2.6\times10^{-6}$ & $1.4\times10^{-11}$ & $1.6\times10^{-2}$ & $3.8\times10^{-4}$ & $2.2\times10^{-7}$ & $0.9282$ & $0.9282$\\
Impurity & $0.5$ & $\gamma=0.6$ & $<10^{-12}$ & $<10^{-12}$ & $<10^{-12}$ & $2.7\times10^{-8}$ & $3.9\times10^{-16}$ & $8.1\times10^{-32}$ & $0.6969$ & $0.6969$\\
Impurity & $1$ & $\gamma=0.6$ & $<10^{-12}$ & $<10^{-12}$ & $<10^{-12}$ & $3.9\times10^{-8}$ & $6.9\times10^{-16}$ & $2.2\times10^{-31}$ & $0.6999$ & $0.6999$\\
Impurity & $\cosh1$ & $\gamma=0.6$ & $<10^{-12}$ & $<10^{-12}$ & $<10^{-12}$ & $4.1\times10^{-8}$ & $6.4\times10^{-16}$ & $1.6\times10^{-31}$ & $0.6980$ & $0.6980$\\
\end{tabular}
\end{ruledtabular}
\end{table*}

The leakage in Fig.~\ref{fig:leakage}(a) and in Table~\ref{tab:leaklong} is obtained from the matrix-product form of $X$. A pulse $\sigma^\alpha_j$ changes the sign of the strings of Pauli matrices that anticommute with it. If $w_j$ is the weight of these strings in $P$, then $\mathcal P_j=2w_j/\|P\|^2$. All the averages were calculated for $L=200$. The zeros of the maps $\E_\alpha$ are kept exactly, so that the relative accuracy does not suffer when $\mathcal P_j$ becomes very small.

For the state that leaks most we maximize the leakage over all the states of the tower, superpositions of eigenstates included. The maximum $\mathcal P_j^{\rm max}$ is the squared operator norm of $[U_j,P]$. Since the pulse acts on a single site, $[U_j,P]$ is a matrix-product operator of bond dimension $16$. We calculate its largest singular value for $L=200$ by sweeping through the chain and optimizing the two singular vectors, which are written as matrix-product states of bond dimension $40$. For $J_d\geq1.4$ a second random initial state gives the same value within $10^{-5}$, and in a chain of $10$ spins the result agrees with exact diagonalization. No eigenstate can leak more than $\mathcal P_j^{\rm max}$. The factor per site in Table~\ref{tab:leak} alternates slightly between even and odd $j$ and is averaged over the two.

\begin{table*}[t]
\caption{Leakage after a rotation of one spin by $\pi$, for the impurity in the isotropic chain. All the values are for a chain of $200$ sites. Columns 2--6: average over the tower, with the factor by which it decreases per site far from the edge. Last columns: largest leakage of any state in the tower, with the factor per site between the most distant sites calculated, $j\simeq20$ for $J_d\leq2$ and $j\simeq10$ for $J_d>2$.}
\label{tab:leak}
\begin{ruledtabular}
\begin{tabular}{|cccccccccc|}
 & \multicolumn{5}{c}{Average} & \multicolumn{4}{c}{State that leaks most}\\
 \hline
$J_d$ & $\mathcal P_1$ & $\mathcal P_5$ & $\mathcal P_{10}$ & Factor & $r_+$ & $\mathcal P_5^{\rm max}$ & $\mathcal P_{10}^{\rm max}$ & Factor & $\cot^2\frac{\pi\gamma}2$\\[2pt]
\hline
$1.4$ & $0.501$ & $0.475$ & $0.175$ & $0.7827$ & $0.7827$ & $0.880$ & $0.401$ & $0.8059$ & $0.8047$\\
$1.5$ & $0.754$ & $0.172$ & $0.012$ & $0.5769$ & $0.5769$ & $0.360$ & $0.034$ & $0.6125$ & $0.6121$\\
$1.6$ & $0.838$ & $0.062$ & $0.0011$ & $0.4474$ & $0.4474$ & $0.138$ & $0.0038$ & $0.4866$ & $0.4862$\\
$1.7$ & $0.876$ & $0.025$ & $1.5\times10^{-4}$ & $0.3597$ & $0.3597$ & $0.058$ & $5.8\times10^{-4}$ & $0.3984$ & $0.3980$\\
$2$ & $0.921$ & $0.0029$ & $1.3\times10^{-6}$ & $0.2141$ & $0.2141$ & $0.0072$ & $6.2\times10^{-6}$ & $0.2459$ & $0.2456$\\
$2.5$ & $0.951$ & $2.3\times10^{-4}$ & $4.8\times10^{-9}$ & $0.1156$ & $0.1156$ & $5.8\times10^{-4}$ & $2.7\times10^{-8}$ & $0.1372$ & $0.1366$\\
$3$ & $0.967$ & $3.5\times10^{-5}$ & $7.5\times10^{-11}$ & $0.0733$ & $0.0733$ & $9.0\times10^{-5}$ & $4.6\times10^{-10}$ & $0.0883$ & $0.0879$\\
$4$ & $0.982$ & $2.3\times10^{-6}$ & $1.7\times10^{-13}$ & $0.0376$ & $0.0376$ & $5.8\times10^{-6}$ & $1.1\times10^{-12}$ & $0.0458$ & $0.0456$\\
\end{tabular}
\end{ruledtabular}
\end{table*}

\begin{table*}[t]
\caption{Leakage after a rotation of the spin at site $j$ by $\pi$ about the $z$ or the $x$ axis, in a chain of $200$ sites. The factors per site are measured far from the edge. The strong zero mode is the case $h=0$.}
\label{tab:leaklong}
\begin{ruledtabular}
\begin{tabular}{|llcccccccc|}
 & & & \multicolumn{2}{c}{$\mathcal P_1$} & \multicolumn{2}{c}{$\mathcal P_5$} & \multicolumn{2}{c}{Factor per site} & \\
 \hline
Defect & $\Delta$ & $\gamma$ or $h$ & $z$ & $x$ & $z$ & $x$ & $z$ & $x$ & $r_+$\\
\hline
Impurity & $0.5$ & $\gamma=0.6$ & $0.861$ & $0.792$ & $0.088$ & $0.090$ & $0.4856$ & $0.4856$ & $0.4856$\\
Impurity & $0.5$ & $\gamma=0.7$ & $0.962$ & $0.887$ & $0.0042$ & $0.0036$ & $0.2251$ & $0.2251$ & $0.2251$\\
Impurity & $\cosh1$ & $\gamma=0.6$ & $0.778$ & $0.834$ & $0.088$ & $0.089$ & $0.4872$ & $0.4872$ & $0.4872$\\
Impurity & $\cosh1$ & $\gamma=0.7$ & $0.872$ & $0.936$ & $0.0034$ & $0.0039$ & $0.2254$ & $0.2254$ & $0.2254$\\
Impurity & $\cosh2$ & $\gamma=0.6$ & $0.678$ & $0.878$ & $0.073$ & $0.079$ & $0.4630$ & $0.4630$ & $0.4630$\\
Impurity & $\cosh2$ & $\gamma=0.7$ & $0.732$ & $0.967$ & $0.0024$ & $0.0034$ & $0.2078$ & $0.2078$ & $0.2078$\\
Field & $0.5$ & $\gamma=0.6$ & $0.389$ & $0.677$ & $0.039$ & $0.040$ & $0.4856$ & $0.4856$ & $0.4856$\\
Field & $0.5$ & $\gamma=0.7$ & $0.258$ & $0.843$ & $0.0023$ & $0.0020$ & $0.2251$ & $0.2251$ & $0.2251$\\
Field & $1$ & $\gamma=0.6$ & $0.322$ & $0.737$ & $0.036$ & $0.036$ & $0.4898$ & $0.4898$ & $0.4898$\\
Field & $1$ & $\gamma=0.7$ & $0.200$ & $0.882$ & $0.0017$ & $0.0018$ & $0.2271$ & $0.2271$ & $0.2271$\\
Field & $\cosh1$ & $\gamma=0.6$ & $0.287$ & $0.769$ & $0.032$ & $0.034$ & $0.4872$ & $0.4872$ & $0.4872$\\
Field & $\cosh1$ & $\gamma=0.7$ & $0.166$ & $0.903$ & $0.0013$ & $0.0017$ & $0.2254$ & $0.2254$ & $0.2254$\\
Field & $\cosh2$ & $\gamma=0.6$ & $0.238$ & $0.821$ & $0.022$ & $0.027$ & $0.4630$ & $0.4630$ & $0.4630$\\
Field & $\cosh2$ & $\gamma=0.7$ & $0.108$ & $0.940$ & $5.7\times10^{-4}$ & $0.0012$ & $0.2078$ & $0.2078$ & $0.2078$\\
Field, weak & $\cosh1$ & $h=0$ & $0.487$ & $0.580$ & $0.227$ & $0.180$ & $0.8435$ & $0.8435$ & $0.8435$\\
Field, weak & $\cosh1$ & $h=0.4$ & $0.374$ & $0.485$ & $0.248$ & $0.197$ & $0.9212$ & $0.9212$ & $0.9212$\\
Field, weak & $\cosh2$ & $h=0$ & $0.131$ & $0.929$ & $0.0043$ & $0.016$ & $0.3887$ & $0.3887$ & $0.3887$\\
Field, weak & $\cosh2$ & $h=1$ & $0.156$ & $0.912$ & $0.0074$ & $0.021$ & $0.4226$ & $0.4226$ & $0.4226$\\
Field, weak & $\cosh2$ & $h=2$ & $0.248$ & $0.824$ & $0.042$ & $0.059$ & $0.5725$ & $0.5725$ & $0.5725$\\
\end{tabular}
\end{ruledtabular}
\end{table*}

Pulses on two neighboring sites, $\sigma^z_j\sigma^z_{j+1}$ or an exchange of the two spins, give the same decay factors as the rotation of a single spin. For $J_d=3$ and $L=200$ their leakage, averaged over the tower, is $1.00$ and $0.85$ times that of the single spin at site $j$. If the state is drawn from the other tower, $\|P\|^2$ in the denominator of Eq.~\eqref{eq:leak} is replaced by $\|1-P\|^2$, which makes the probability three times smaller for the impurity. For an arbitrary pulse that acts on site $j$ or beyond it,
\begin{equation}
\mathcal P_j\leq\frac{2\|P-P_{<j}\|^2}{\|P\|^2},
\end{equation}
where $P_{<j}$ is the part of $P$ that acts only on the sites before $j$. The right-hand side decreases as $r_+^{\,j}$.

\head{Time evolution} All the time evolutions in this paper are calculated in the
same way. The observable $O(t)$ is written as a matrix-product operator and advanced
by time-evolving block decimation (TEBD) with ITensor~\cite{itensor,itensorpaper}.
In every time step $e^{iH\delta t}$ is split into factors that act on two
neighboring spins. After each factor the bond between the two spins is truncated:
the smallest singular values are discarded up to a relative weight given by the
cutoff, and at most $\chi$ are kept. The fourth-order decomposition consists of five
second-order steps, each of them one sweep through the chain and one sweep back. The
values of $\chi$, the cutoff, and $\delta t$ are given in the captions. The
autocorrelation at the time $2t$ follows from $(O|O(2t))=(O(-t)|O(t))$. The matrices
of $H$ and $O$ in the basis of the $\sigma^z_j$ are real, so that $O(-t)$ is the
complex conjugate of $O(t)$ and a single evolution is sufficient.

The averages in Fig.~\ref{fig:strength} for $N=50$, $75$, and $100$ agree within
$5\times10^{-5}$, so that the far end of the chain does not influence them. At
$\Delta=0$ the autocorrelation of the edge spin is known exactly,
$C_Z(t)=|(e^{-iAt})_{11}|^2$, where the matrix $A$ has the elements $A_{11}=2h$ and
$A_{j,j+1}=A_{j+1,j}=2$. The averages in Fig.~\ref{fig:strength}(b) agree with the
exact ones, taken at the same discrete times, within $6\times10^{-5}$. This tests
the time step but not the truncation, because at $\Delta=0$ the operator has bond
dimension four at all times. For $\Delta\neq0$ the accuracy is limited by the bond
dimension, as Appendix~\ref{app:overlap} shows for $B_{\rm an}$.

\head{Bethe roots of all the eigenstates} The statement that the tower consists of the states with the boundary root concerns every eigenstate and can be tested completely only in short chains. We solved the equation $\Lambda_k(v)\Q_k(v)=A(v)\Q_k(v-i)+D(v)\Q_k(v+i)$ for the polynomial $\Q_k$ in every eigenstate of chains with $6$ and $8$ spins in a field, for $\gamma=0.62$, $0.75$, and $0.85$, and $\Delta=0.22$, $0.59$, $1$, $\cosh1$, and $\cosh2$. All the states with $\langle k|X|k\rangle/c_L>1/2$ contain the boundary root, and no other state does. In some states outside of the tower a root lies close to $\mu_b$ as well, but there it belongs to a longer string that also contains a root equally close to $\mu_b-i$. The same was found for the weak field at $\Delta=\cosh2$, $\gamma=0.75$ and $0.85$. For $\gamma=0.62$ and for the weak field only the states with up to $N/2$ flipped spins were used. For the fields $h=1$ at $\Delta=\frac12$ and $h=1.6$ at $\Delta=1$, which lie
between $\Delta$ and $1+\Delta$, we did the same for the states with up to $N/2$
flipped spins in chains of $8$ and $9$ spins. No state contains $\mu_b$ on its own.
The pair $\mu_b$, $\mu_b+i$ is present in all the states with
$\langle k|P_{2,1}|k\rangle>1/2$ and in no other state, again apart from longer
strings that also contain a root close to $\mu_b-i$.

\head{Comparison with Prosen's mode} The tensors of Ref.~\cite{Prosen2026} were taken from its Eqs.~(8)--(14), (24), and (25), with the boundary parameter $J_d\tau$, and checked against its Eqs.~(9) and (10). The conserved charge of the circuit also follows from Eq.~\eqref{eq:nested}. One replaces $R_{aj}(v)$ by $R_{aj}(v-\frac\tau2)$ on the way to the far end and by $R_{aj}(v+\frac\tau2)$ on the way back, and the same for the spin $b$, and takes $\gamma$ from $1/J_d=1-\gamma^2-\tau^2/4$. In this form we calculated the normalized overlap with $Q$ for $L=200$. It is $1-c\,\tau^2$ for small $\tau$, with $c=52.2$, $10.2$, $2.94$, $1.32$, $0.544$, $0.354$, and $0.286$ for $J_d=1.4$, $1.5$, $1.7$, $2$, $3$, $5$, and $10$. The tensors of Ref.~\cite{Prosen2026} give the same coefficients for $60$ sites.

\head{Memory of the edge spin below the threshold} The onset of the memory at $h=1-\Delta$ was tested for $\Delta=0.3$, $0.5$, and $0.7$ in a chain of $N=100$ spins. For $\Delta=0.5$ we use the data of Fig.~\ref{fig:strength}(b). For the other two we evolved $\sigma^z_1$ with $\chi=128$, a cutoff of $10^{-10}$, and $\delta t=0.2$. Above the onset the average over $12\leq t\leq16$ is close to the sum of all the charges, Eq.~\eqref{eq:sum}. For $\Delta=0.3$ it is $0.062$ and $0.129$ at $h=0.9$ and $1.1$, while Eq.~\eqref{eq:sum} gives $0.064$ and $0.129$. For $\Delta=0.7$ it is $0.027$ and $0.079$ at $h=0.5$ and $0.7$, compared with $0.032$ and $0.080$. For $\Delta=0.5$ it is $0.157$ at $h=1$, compared with $0.154$. At and below the onset the signal is small and still decreasing at $t=16$. For $\Delta=0.3$ the average over the last window is $0.022$ at $h=0.7$ and $0.007$ at $h=0.5$, close to the contributions $0.020$ and $0.0065$ of the further charge $P_{2,3}$ (Appendix~\ref{app:higher}). For $\Delta=0.7$ the further charges contribute less than $2\times10^{-4}$. There the average falls from $0.016$ in $4\leq t\leq6$ to $0.004$ in $12\leq t\leq16$ at $h=0.2$, and it is $0.007$ in the last window at $h=0.3$.

\section{Larger auxiliary spins}\label{app:higher}

Throughout this appendix $n=p+q-1$ and $N_a=n+1=p+q$ is the dimension of the auxiliary spin $n/2$. We write $\zeta=ig$ with $g=1-\gamma$ and $s(x)=\sin(\theta x)/\sin\theta$, which becomes $s(x)=x$ at $\Delta=1$.

\head{Fusion} Let $S_n$ map the spin-$n/2$ space onto the symmetric subspace of $n$ spins $1/2$. The fused $R$ matrix and the fused reflection matrix are
\begin{equation}
\begin{aligned}
R^{(n)}_{aj}(v)&=S_n^{\,T}R_{a_1j}(v)R_{a_2j}(v-i)\cdots R_{a_nj}(v_n)\,S_n,\\
K^{(n)}_a(v)&=S_n^{\,T}\prod_{k=1}^{n}\Big[\prod_{l<k}R_{a_la_k}(v_l+v_k)\Big]K_{a_k}(v_k)\,S_n,
\end{aligned}
\label{eq:fused}
\end{equation}
with $v_k=v-(k-1)i$. For the charge $P_{p,q}$ the outer loop $a$ has $v=u_p$ and the inner loop $b$ has $w=u_p-i+\delta$. The matrix at the edge is the leading term for $\delta\to0$,
\begin{equation}
\begin{split}
K^{(n)}_a(u_p)\,R^{(n,n)}_{ab}(u_p+w)\,K^{(n)}_b(w)\,R^{(n,n)}_{ab}(w-u_p)\\
=\delta^{\,n}M_0+O(\delta^{\,n+1}),
\end{split}
\label{eq:M0n}
\end{equation}
where $R^{(n,n)}$ is fused in both spaces. For $n=1$ this is $M_0\propto\Pi_a\widetilde K_b$. The sites dress $M_0$ as in Eq.~\eqref{eq:Xab}, with $R_{aj}(u)$ and $R_{bj}(u-i)$ replaced by $R^{(n)}_{aj}(u_p)$ and $R^{(n)}_{bj}(u_p-i)$.

\head{Fusion relation} Let $\tau_n(v)$ be the transfer matrix with auxiliary spin $n/2$, $\tau_1=\tau$ and $\tau_0=1$. All $\tau_n(v)$ commute with each other and with $H$. Let $A(v)$ and $D(v)$ be the two coefficient functions of the $T$--$\Q$ relation. In the product $\tau(v)\tau(v-i)$ the $\Q$-ratios of the term $A(v)D(v-i)$ cancel, so that this term is the same number for all eigenstates. The rest is $\tau_2(v)$. Repeating this step gives
\begin{equation}
\begin{gathered}
\tau_n(v)\,\tau_n(v-i)=f_n(v)+\tau_{n+1}(v)\,\tau_{n-1}(v-i),\\
f_n(v)=\prod_{k=0}^{n-1}A(v-ki)\,D(v-ki-i).
\end{gathered}
\label{eq:fusion}
\end{equation}
In the boundary field $A(v)$ vanishes at $v=u$. The number $f_n(v)$ therefore has a simple zero at each of the $n$ points $v=u_p$ of Eq.~\eqref{eq:up}. This is the origin of the $n$ possible values of $p$.

\head{Projector property} In the nested form the number $f_n(v)$ is the contribution of the singlet of $a$ and $b$, and $\tau_{n+1}(v)\tau_{n-1}(v-i)$ is the contribution of the other states of the two auxiliary spins. If these states decay along the chain, the second term is exponentially small compared to the bulk factors of $f_n$. For an eigenstate with eigenvalues $\Lambda_n(v)$ we then have
\begin{equation}
\Lambda_n(v)\,\Lambda_n(v-i)=f_n(v)+O(e^{-cL})
\label{eq:inversion}
\end{equation}
on a small circle around $u_p$, where the bulk factors have been divided out. Since $f_n$ has one simple zero inside the circle, the left-hand side also has exactly one zero there. It belongs either to $\Lambda_n(v-i)$ or to $\Lambda_n(v)$. We define
\begin{equation}
P_{p,q}=\lim_{L\to\infty}\frac{\tau_n(u_p)\,\tau_n'(u_p-i)}{f_n'(u_p)} .
\label{eq:Pn}
\end{equation}
The derivative of Eq.~\eqref{eq:inversion} at $u_p$ gives
\begin{equation}
P_{p,q}+\frac{\tau_n'(u_p)\,\tau_n(u_p-i)}{f_n'(u_p)}=1 .
\end{equation}
If the zero belongs to $\Lambda_n(v-i)$, the second term vanishes and $P_{p,q}=1$. If it belongs to $\Lambda_n(v)$, the first term vanishes and $P_{p,q}=0$. Hence $P_{p,q}^2=P_{p,q}$. Equivalently, $P_{p,q}$ counts the zeros of $\Lambda_n(w)$ at $w=u_p-i$,
\begin{equation}
P_{p,q}=\oint\frac{dw}{2\pi i}\,\tau_n(w)^{-1}\tau_n'(w).
\label{eq:contour}
\end{equation}
The operator in Eq.~\eqref{eq:Pn} is a product of transfer matrices and commutes with $H$. Its nested form starts with $M_0$ of Eq.~\eqref{eq:M0n}. The derivative acts at the far end, where the closing matrix gives zero on the singlet, as for $n=1$ in Appendix~\ref{app:flat}. For $n=1$, $f_1'(u)=A'(u)D(u-i)$ and Eq.~\eqref{eq:Pn} is the projector of the main text.

\head{Condition for localization} It remains to show when only the singlet survives. The dressing depends on $n$ and on the center $iy$ of the spectral parameters of the outer loop, $y=(p-q)/2-g$. For real $y$ the matrices $\mathsf R_j$ are real up to a common phase. For $\Delta\neq1$ and $n\geq2$ the matrix $R^{(n)}$ of Eq.~\eqref{eq:fused} is not symmetric. In this section we therefore rescale the basis of each fused spin, $R^{(n)}\to d^{1/2}R^{(n)}d^{-1/2}$ with the diagonal matrix $d=S_n^{\,T}\prod_{k<l}R_{a_ka_l}\big((l-k)i\big)S_n$. This does not change the charge or the eigenvalues of $\E_0$. Now $R^{(n)}$ is symmetric, and $\mathsf R_j^T$ is the adjoint of $\mathsf R_j$. The map $\E_0$ and its adjoint,
\begin{equation}
\E_0^*(O)=\frac{1}{2\rho_n^2}\tr_j\!\big[\mathsf R_j^TO\,\mathsf R_j\big],\quad
\rho_n=s\big(\tfrac{N_a}2+y\big)\,s\big(\tfrac{N_a}2-y\big),
\end{equation}
therefore take positive matrices to positive matrices. The singlet has the eigenvalue one. Consider first $\Delta=1$, and let $\mathcal C=(\bm S_a+\bm S_b)^2$ be the square of the total auxiliary spin. With $\mathsf R_j\propto(y+\frac12+\bm S_a\cdot\bm\sigma_j)(y-\frac12+\bm S_b\cdot\bm\sigma_j)$ one finds
\begin{equation}
\E_0^*(\mathcal C)=\mathcal C-\frac{2}{\rho_n^2}\left(\tfrac14-y^2\right)\mathcal C^{\,2} .
\label{eq:casimir}
\end{equation}
The matrix $\mathcal C$ is zero on the singlet and positive on all other states. For $|y|<\frac12$ Eq.~\eqref{eq:casimir} gives $\E_0^*(\mathcal C)\leq(1-\epsilon)\,\mathcal C$ with $\epsilon>0$. Since $\E_0^*$ preserves positivity, $(\E_0^*)^k(O)\leq{\rm const}\times(1-\epsilon)^k\,\mathcal C$ for every positive $O$ that vanishes on the singlet, and all states except the singlet decay. The matrix elements between the singlet and the other states decay as well, by the Cauchy--Schwarz inequality. At $|y|=\frac12$ the matrix $\mathcal C$ is a second fixed point, and for larger $|y|$ the other states grow. This proves Eq.~\eqref{eq:pq} at $\Delta=1$ for all $n$.

For $\Delta\neq1$ the case $n=1$ is solved in Appendix~\ref{app:column}. For larger $n$ the matrix that replaces $\mathcal C$ is
\begin{equation}
\begin{split}
\mathcal C_\theta={}&S_a^+S_b^-+S_a^-S_b^++\frac{1}{\sin^2\theta}\big[\cos\theta\,\cos\theta(S^z_a-S^z_b)\\
&-\cos N_a\theta\,\cos\theta(S^z_a+S^z_b)\big],
\end{split}
\label{eq:qcasimir}
\end{equation}
where $S^\pm$ are the $q$-deformed spin operators, $[S^+,S^-]=\sin(2\theta S^z)/\sin\theta$. It is zero on the singlet and satisfies $\E_0^*(\mathcal C_\theta)=\mathcal C_\theta$ at $|y|=\frac12$. We do not have a proof of the inequality $\E_0^*(\mathcal C_\theta)<\mathcal C_\theta$ for $|y|<\frac12$. We verified it, and the fixed point at $|y|=\frac12$, numerically for $n\leq6$, for $\Delta>1$ and for $\Delta<1$ with $n\mathrel{<}\pi/\theta-1$. At $n=\pi/\theta-1$ the matrix $\mathcal C_\theta$ vanishes also on other states. There we calculated the eigenvalues of $\E_0$ directly for $n=2,3,4$, and on the other states they are smaller than one for $|y|<\frac12$. If $n$ lies between $\pi/\theta-1$ and $\pi/\theta$, the largest eigenvalue of $\E_0$ on the other states reaches one already at $|y|=\frac12(\pi/\theta-n)$, which we also verified numerically for $n\leq6$. Together these conditions are Eq.~\eqref{eq:pq}.

The lowest charge at a given field is $P_{p_0,1}$ with $p_0=\lfloor2(1-\gamma)\rfloor+1$, where $p_0$ is the length of the shortest string that is bound in the all-up background. For $\Delta>1$, $\sin\theta x$ is replaced by $\sinh\eta x$ if $h>\sinh\eta$. If $h<\sinh\eta$, $u$ is shifted by $-\pi/(2\eta)$ and $\sin\theta x$ is replaced by $\cosh\eta x$ in Eq.~\eqref{eq:zpq}, with $h=\sinh\eta\tanh[\eta(1-\gamma)]$.

\head{Freezing the first spin} The overlaps follow from a property of chains in which the first site has its own spectral parameter $\xi$, that is, $R_{a1}(v)$ is replaced by $R_{a1}(v-\xi)$ on the way to the edge and by $R_{a1}(v+\xi)$ on the way back. The transfer matrices still commute, and $P_{p,q}$ is still given by Eq.~\eqref{eq:Pn}. The map $\E_0$ of the first site now depends on $\xi$, but by the Yang--Baxter equation it commutes with the maps of the other sites. It has the same left eigenvector $\Omega$ with the eigenvalue one. The trace of $P_{p,q}$ therefore does not depend on $\xi$. The same holds for the trace of a product of two charges.

At $\xi=\zeta$ the first spin freezes. If it points up, it changes the reflection matrix of the remaining chain into
\begin{equation}
\begin{split}
&\phi(v+\zeta)\,\phi(v-\zeta+i)\\
&\quad\times{\rm diag}\big[\phi(\zeta+i+v),\,\phi(\zeta+i-v)\big],
\end{split}
\label{eq:frozen}
\end{equation}
which is the original one with $g\to g+1$, up to a factor. If it points down, one obtains $g\to g-1$ with the factor $\phi(\zeta-v)\phi(v+\zeta+i)$. The transfer matrices are block triangular in the first spin, so that traces only need these two blocks. The point $u_p$ is the same for $(g,p)$ and for $(g\pm1,p\pm1)$, and so is $y$. Equation~\eqref{eq:contour} then shows that $P_{p,q}$ acts on the rest of the chain as $P_{p+1,q-1}$ if the first spin points up and as $P_{p-1,q+1}$ if it points down. At the two ends one has $P_{0,N_a}=1$ and $P_{N_a,0}=0$, because in the first case the zero at $u_p-i$ sits in the factor of Eq.~\eqref{eq:frozen} for the down spin and in the second case there is no zero.

\head{Overlaps between the charges} For the trace $t_p=(1|P_{p,q})$ this gives
\begin{equation}
t_p=\tfrac12\left(t_{p+1}+t_{p-1}\right),\qquad t_0=1,\quad t_{N_a}=0 ,
\label{eq:harmonic}
\end{equation}
at fixed $N_a$, with the solution $t_p=q/(p+q)$. This is the probability that a symmetric random walk reaches $+p$ before $-q$, where a down spin is a step $+1$ and an up spin a step $-1$. For two charges both labels move together, $p\to p\pm1$ and $p'\to p'\pm1$, and $(P_{p,q}|P_{p',q'})$ is the probability that both events occur in the same walk. For $p\leq p'$ and $q\leq q'$ the walk first has to reach $+p$ and from there $+p'$, which gives
\begin{equation}
(P_{p,q}|P_{p',q'})=\frac{q}{p+q}\,\frac{p+q'}{p'+q'} .
\label{eq:walk}
\end{equation}

\head{Overlap with the edge spin} Let $e_p=(H|P_{p,q})$. Since $P_{p,q}$ is a projector that commutes with $H$, $\Tr(H\,\partial_hP_{p,q})=0$, and
\begin{equation}
(\sigma^z_1|P_{p,q})=\frac{\partial e_p}{\partial h} .
\label{eq:HF}
\end{equation}
The Hamiltonian is the logarithmic derivative of $\tau(v)$ at $v=0$. In a chain with $\xi\neq0$ at the first site it defines a Hamiltonian $H_\xi$, and $(H_\xi|P_{p,q})-(1|H_\xi)(1|P_{p,q})$ does not depend on $\xi$, by the argument given above for the trace, applied to $\tau(v)$ and the two loops of $P_{p,q}$ together. At $\xi=\zeta$ the first spin is frozen, and $H_\xi$ is the Hamiltonian of the remaining chain with $g\pm1$ plus the logarithmic derivative of the factors in and below Eq.~\eqref{eq:frozen},
\begin{equation}
\begin{gathered}
c_\up=C(g)-C(g-1),\qquad c_\dn=C(g+1)-C(g),\\
C(x)=\sin\theta\,\cot\theta x,\qquad C(g)=h .
\end{gathered}
\end{equation}
With $t_{p\pm1}=t_p\mp1/N_a$ one obtains, for fixed $y$ and $g_p=(p-q)/2-y$,
\begin{equation}
e_p=\tfrac12(e_{p+1}+e_{p-1})+\frac{C(g_{p+1})-2C(g_p)+C(g_{p-1})}{2N_a} .
\end{equation}
Hence $e_p+C(g_p)/N_a$ is linear in $p$. Since $H$ is traceless, $e_0=e_{N_a}=0$, and with $g_0=g-p$ and $g_{N_a}=g+q$
\begin{equation}
e_p=-\frac{1}{p+q}\left[h+\frac{q\,C(p-g)-p\,C(q+g)}{p+q}\right].
\label{eq:energyP}
\end{equation}
The derivative with respect to $h=C(g)$ uses $C'(x)\propto-1/\sin^2\theta x$ and gives Eq.~\eqref{eq:zpq}. The terms $C(p-g)$ and $C(q+g)$ have their origin in the two ends of the walk. They give the weights $U_p$ and $V_q$ of the up and the down background. By Appendix~\ref{app:energy}, the weight of the bound string of $p$ flipped spins is
multiplied by $1-U_p$ if the string is moved by one site. Therefore $U_p$ is the
probability to find the edge spin flipped.

\head{Mazur bound with all charges} Order the charges by $n$, starting from $P_{p_0,1}$. Equation~\eqref{eq:pq} then raises $p$ and $q$ in turn. If $P'$ follows $P$ and $M=p+q$ belongs to $P$, Eq.~\eqref{eq:walk} shows that $P'-\frac{M}{M+1}P$ (for a step in $p$) and $(1-P')-\frac{M}{M+1}(1-P)$ (for a step in $q$) are orthogonal to the identity-subtracted charges that come before. Their norms are $q/(M+1)^2$ and $p/(M+1)^2$. With $z_{p,q}=(\sigma^z_1|P_{p,q})$ the bound becomes
\begin{equation}
\begin{split}
D_Z\geq{}&\frac{(p_0+1)^2}{p_0}\,z_{p_0,1}^2\\
&+\sum_{\rm steps}\frac{(M+1)^2}{c}\left(z_{\rm new}-\frac{M}{M+1}\,z_{\rm old}\right)^2,
\end{split}
\label{eq:sum}
\end{equation}
where $c=q$ for a step in $p$ and $c=p$ for a step in $q$. For $\Delta=\cos(\pi/m)$ with integer $m$ the sum is finite and contains all the charges.

For other $\Delta<1$ there are charges beyond Eq.~\eqref{eq:pq}. We find numerically that $P_{p,q}$ is localized when $|s(p-g)|$ and $|s(q+g)|$ are both larger than $|s(x-g)|$ for every integer $x$ with $-q<x<p$. For $n<\pi/\theta$ this is Eq.~\eqref{eq:pq}, but the condition can also hold for $n>\pi/\theta$. At $\Delta=0.3$, for example, $P_{2,3}$ is localized for $0.325<h<1.3$. The further charges contribute at most $0.022$ to $D_Z$ for $h\leq1-\Delta$.

\head{What is not proved} Two points rest on numerical evidence. The first is the localization range for $\Delta\neq1$ and $n\geq2$, as described above. The second concerns the correction in Eq.~\eqref{eq:inversion}. The spectrum of $\E_0$ shows that it vanishes on average over the eigenstates. That it is small for almost every eigenstate, and that products of two charges converge, requires the decay of the corresponding map for two copies of the auxiliary spins. For $n=1$ this map is discussed in Appendix~\ref{app:column}. For $n=2$ and $3$ we checked the convergence numerically.

\head{Numerical tests} For $n=1,2,3$ and $14$ pairs $(\Delta,h)$ with $\Delta$ between $0.3$ and $\cosh2$, we evaluated the matrix-product form in the semi-infinite chain. The commutator with $H$, traced over all sites but the first four, is smaller than $2\times10^{-12}$ relative to the norm of the charge. The overlaps agree with Eqs.~\eqref{eq:zpq} and~\eqref{eq:walk} within $10^{-9}$. The two blocks of the frozen spin and Eq.~\eqref{eq:energyP} were tested in the same way for $n\leq3$. The symbols in Fig.~\ref{fig:charges} were obtained by evolving $\sigma^z_1$ as a matrix-product operator of bond dimension $128$ in a chain of $100$ spins. For $\Delta=1/2$, and for $\Delta=1$ with $h\geq1/2$, they agree with Eq.~\eqref{eq:sum} within $0.01$, and for $\Delta=\cosh2$ within $0.015$ except at $h=\sinh2$. At $\Delta=0$, where the exact value is known, the same time average differs from it by up to $0.015$.

\head{Second charge of the impurity} For the impurity, the same steps apply with $K_a(v)=R_{a0}(v+i\gamma)R_{a0}(v-i\gamma)$ and $J_d>0$. The fused reflection matrix has its zeros only at the first and the last of the $n$ spectral parameters, at $y=\pm\frac{n+1}2\pm\gamma$ up to multiples of $\pi/\theta$. The charge $Q$ belongs to $n=1$ and $y=\gamma-1$. For $\Delta<1/2$ and $\gamma<1$ there are two more solutions inside the range $|y|<\frac12\min(1,\pi/\theta-n)$,
\begin{equation}
\begin{aligned}
n=1:&\quad y=1+\gamma-\tfrac{\pi}{\theta},\quad \gamma>\tfrac{\pi}{\theta}-\tfrac32,\\
n=2:&\quad y=\tfrac32+\gamma-\tfrac{\pi}{\theta},\quad \tfrac12\!\left(\tfrac{\pi}{\theta}-1\right)<\gamma<\tfrac12\!\left(\tfrac{3\pi}{\theta}-5\right).
\end{aligned}
\label{eq:yimp}
\end{equation}
Together they cover $\gamma>\frac12(\pi/\theta-1)$, which is Eq.~\eqref{eq:second}. At $\Delta=0$ this is the threshold $J_d=\sqrt2$ at which both orbitals of Appendix~\ref{app:overlap} are bound. For $\frac12\leq\Delta\leq1$ and $\gamma<1$ there is no further solution. For $n=1$
the second charge is $1$ minus the projector $P$ of the chain with $-\Delta$ in
which every second spin is rotated by $\pi$ about the $z$ axis, as described in
Sec.~\ref{sec:memory}, and its overlaps with $B$ and $B_{\rm an}$ follow from
Appendix~\ref{app:overlap}. For $n=2$ we evaluated them from the matrix-product form
and have no closed formula. For $\Delta=0.1$ and $\gamma=0.9$ ($J_d=4.86$), $Q$ and the second charge together give $0.793$ for the memory of $B_{\rm an}$, and exact infinite-time averages for $N\leq12$, extrapolated to $N\to\infty$, give $0.792$.

\head{Even charge at zero field} In the gapped regime $\gamma\to1$ for $h\to0$, and
Eq.~\eqref{eq:pq} selects the charges with $p=q$. The argument that leads to
Eq.~\eqref{eq:flipgen} holds for each of them, so that at $h=0$ every
$Q_{p,p}=2P_{p,p}-1$ is odd under the spin flip. The product $Q_{1,1}Q_{2,2}$ is
even. It is conserved and localized like its two factors, and by Eq.~\eqref{eq:walk}
its average is $\frac12$. We evaluated its overlaps with $B$ and $B_{\rm an}$ from
the matrix-product forms of the two factors. The constant $f_n'(u_p)$ in
Eq.~\eqref{eq:Pn} vanishes at $h=0$, so that we took the limit $h\to0$ of the values
at small fields. With an impurity, the reflection matrix of the weak field stands
between the two $R$ matrices of Eq.~\eqref{eq:K}. Then $Q_{1,1}$ becomes $-\Psi$ of
Eq.~\eqref{eq:Psi} for $h\to0$, and the product is again conserved, even, and
localized.

\bibliography{references}
\end{document}